\documentclass[letterpaper,twocolumn,10pt]{article}
\usepackage{usenix}
\makeatletter
\g@addto@macro\UrlBreaks{\do\0\do\1\do\2\do\3\do\4\do\5\do\6\do\7\do\8\do\9\do\-}
\makeatother
\hypersetup{
  pdftitle={Chameleon: Compute in HE, Re-encode via MPC for Private Transformer Inference},
  pdfauthor={Caokai Liang, Xinyuan Qian, Xiangfu Song, Hongwei Li, Guowen Xu}
}

\usepackage{tikz}
\DeclareRobustCommand{\correspondingmark}{%
  \tikz[x=1em,y=1em,baseline=0pt,
        line width=.056em,line join=round,black]{%
    \draw (0,0) rectangle (1.04,.66);
    \draw (0,.66) -- (.52,.32) -- (1.04,.66)
          (0,0) -- (.43,.36)
          (1.04,0) -- (.61,.36);
    \fill (.52,.33) circle[radius=.108em];
  }%
}
\usepackage{amsmath}
\usepackage{amssymb}
\usepackage{amsthm}
\usepackage{graphicx}
\usepackage{stmaryrd}
\newtheorem{theorem}{Theorem}

\theoremstyle{definition}

\theoremstyle{plain}

\usepackage{multirow}
\usepackage{array}
\usepackage{tabularx}
\usepackage{booktabs}
\usepackage{colortbl}
\definecolor{TableHeaderBlue}{HTML}{E4ECF6}
\definecolor{TableHeaderBlueLight}{HTML}{F2F6FB}
\definecolor{BestCellYellow}{HTML}{FFF4CC}

\newcommand{\tableheadstyle}{\fontsize{8}{9.2}\selectfont\bfseries}
\newcommand{\tablesubheadstyle}{\fontsize{7}{8.1}\selectfont\bfseries}
\newcommand{\tablelabelstyle}{\fontsize{8}{9.2}\selectfont}
\newcommand{\tabledatastyle}{\fontsize{7.6}{8.5}\selectfont}
\newcommand{\tablecompactstyle}{\fontsize{7.2}{8.0}\selectfont}

\newcommand{\TblHead}[1]{{\tableheadstyle #1}}
\newcommand{\TblSubHead}[1]{{\tablesubheadstyle #1}}

\newcolumntype{T}{>{\tablelabelstyle\centering\arraybackslash}c}
\newcolumntype{D}{>{\tabledatastyle\centering\arraybackslash}c}
\newcolumntype{H}{>{\tablelabelstyle\centering\arraybackslash}X}
\newcolumntype{Y}{>{\tabledatastyle\centering\arraybackslash}X}
\newcolumntype{U}{>{\hsize=1.18\hsize\linewidth=\hsize\tablecompactstyle\centering\arraybackslash}X}
\newcolumntype{V}{>{\hsize=1.20\hsize\linewidth=\hsize\tablecompactstyle\centering\arraybackslash}X}
\newcolumntype{E}{>{\hsize=.95\hsize\linewidth=\hsize\tablecompactstyle\centering\arraybackslash}X}
\newcolumntype{Z}{>{\hsize=.76\hsize\linewidth=\hsize\tablecompactstyle\centering\arraybackslash}X}
\newcolumntype{P}{>{\hsize=1.8\hsize\linewidth=\hsize\tablelabelstyle\centering\arraybackslash}X}
\newcolumntype{Q}{
  >{\hsize=1.70\hsize\linewidth=\hsize
    \tablelabelstyle\centering\arraybackslash}X}

\newcolumntype{R}{
  >{\hsize=.80\hsize\linewidth=\hsize
    \tabledatastyle\centering\arraybackslash}X}

\newcolumntype{S}{
  >{\hsize=.80\hsize\linewidth=\hsize
    \tabledatastyle\centering\arraybackslash}X}

\newcolumntype{J}{
  >{\hsize=1.30\hsize\linewidth=\hsize
    \tablelabelstyle\centering\arraybackslash}X}
\newcolumntype{K}{>{\hsize=.55\hsize\linewidth=\hsize\tabledatastyle\centering\arraybackslash}X}
\newcolumntype{L}{>{\hsize=.95\hsize\linewidth=\hsize\tabledatastyle\centering\arraybackslash}X}
\newcolumntype{M}{>{\hsize=1.225\hsize\linewidth=\hsize\tabledatastyle\centering\arraybackslash}X}
\newcommand{\TblBandSpan}[2]{%
  \multicolumn{#1}{>{\columncolor{TableHeaderBlue}}c}{\TblHead{#2}}}

\usepackage[ruled,resetcount]{algorithm2e}

\SetAlgorithmName{Protocol}{Protocol}{List of Protocols}
\SetAlgoCaptionSeparator{:}

\SetNlSty{textbf}{}{}\SetAlFnt{\fontsize{11}{13.2}\selectfont}\SetAlCapFnt{\fontsize{11}{13.2}\selectfont}\SetAlCapNameFnt{\fontsize{11}{13.2}\selectfont\bfseries}
\SetAlgoNlRelativeSize{0}
\SetAlgoSkip{smallskip}

\SetKwInOut{KwInput}{Input}
\SetKwInOut{KwOutput}{Output}

\begin{document}

\date{}
\title{\Large\bfseries Chameleon: Compute in HE, Re-encode via MPC\\
  for Private Transformer Inference}
\author{%
  {\upshape
  Caokai Liang\textsuperscript{1},\quad
  Xinyuan Qian\textsuperscript{1,\,\correspondingmark},\quad
  Xiangfu Song\textsuperscript{2},\quad
  Hongwei Li\textsuperscript{1},\quad
  Guowen Xu\textsuperscript{1,\,\correspondingmark}}\\[5pt]
  \textsuperscript{1}University of Electronic Science
  and Technology of China\\[2pt]
  \textsuperscript{2}Nanyang Technological University%
}
\maketitle
\thispagestyle{empty}

\begingroup
  \renewcommand{\thefootnote}{\correspondingmark}
  \footnotetext[0]{\hspace{.35em}%
    \begin{tabular}[t]{@{}l@{}}
      Corresponding authors\\
      Xinyuan Qian (xinyuanqian@outlook.com)\\
      Guowen Xu (guowen.xu@uestc.edu.cn)
    \end{tabular}}
\endgroup

\begin{abstract}
Privacy-preserving Transformer inference seeks to protect both user inputs and proprietary model parameters while revealing only the prescribed output. Existing hybrid systems typically evaluate linear operators with homomorphic encryption (HE) and nonlinear operators with secure multiparty computation (MPC), but interactive nonlinear evaluation makes inference highly sensitive to network latency.

We present Chameleon, a low-interaction hybrid framework that evaluates all Transformer operators in HE while restricting MPC to secure re-encoding and refresh at selected HE-block boundaries, thereby replacing frequent operator-level interaction with sparse block-level interaction. Realizing this design efficiently, however, is challenging because different operators favor different HE representations, while matrix-multiplication placement and modulus-chain provisioning critically affect homomorphic cost.
Chameleon addresses this challenge with \emph{HE Computation, MPC Re-encoding (HCMR)}, whose dedicated execution rules enable efficient composition of heterogeneous HE representations while avoiding model-wide bootstrapping. To accelerate matrix-heavy blocks, Chameleon further introduces \emph{subring-adaptive SinC packing} for BLAS-reduced matrix multiplication, packing independent block-product tasks into otherwise unused SinC capacity without modifying the underlying matrix-multiplication kernels.
In matched CPU experiments, Chameleon achieves up to 4.0$\times$ and 3.5$\times$ speedups over BLB and BumbleBee. On BERT-base, it uses 22.8$\times$ and 32.6$\times$ fewer interaction rounds than BLB and BOLT. At 400 Mbps, raising RTT from 0.5 to 120 ms adds only 16 seconds, versus 4.9 and 10.9 minutes for BLB and BumbleBee.
\end{abstract}

\section{Introduction}
\label{sec:introduction}

Transformer models~\cite{transformer} such as BERT~\cite{bert}, GPT~\cite{gpt}, and LLaMA~\cite{llama} have become central to machine-learning-as-a-service applications, including question answering~\cite{rag}, content generation~\cite{bart}, and code completion~\cite{intellicode}.
In these applications, a remote service provider hosts a commercially valuable proprietary model, while users submit inputs that may contain personal, medical, financial, or business-sensitive information.
Private Transformer inference aims to protect the client input from the service provider and the model parameters from the client, except for information necessarily revealed by the prescribed output~\cite{iron}.

\begin{figure}[t]
\centering
\includegraphics[width=\columnwidth]{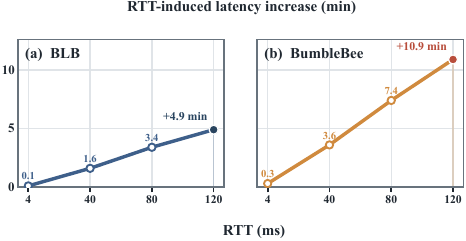}
\caption{RTT-induced latency increase relative to the 0.5-ms setting for (a) BLB~\cite{blb} and (b) BumbleBee~\cite{bumblebee} on BERT-base-128 at 400~Mbps (CPU).
The 0.5-ms baselines are 7.9 and 2.4~min, respectively; the plotted curves start at 4~ms.}
\label{fig:intro-rtt-sensitivity}
\end{figure}

\begin{figure*}[t]
    \centering
    \includegraphics[
        width=0.98\textwidth,
        trim=12pt 254pt 541pt 14pt,
        clip
    ]{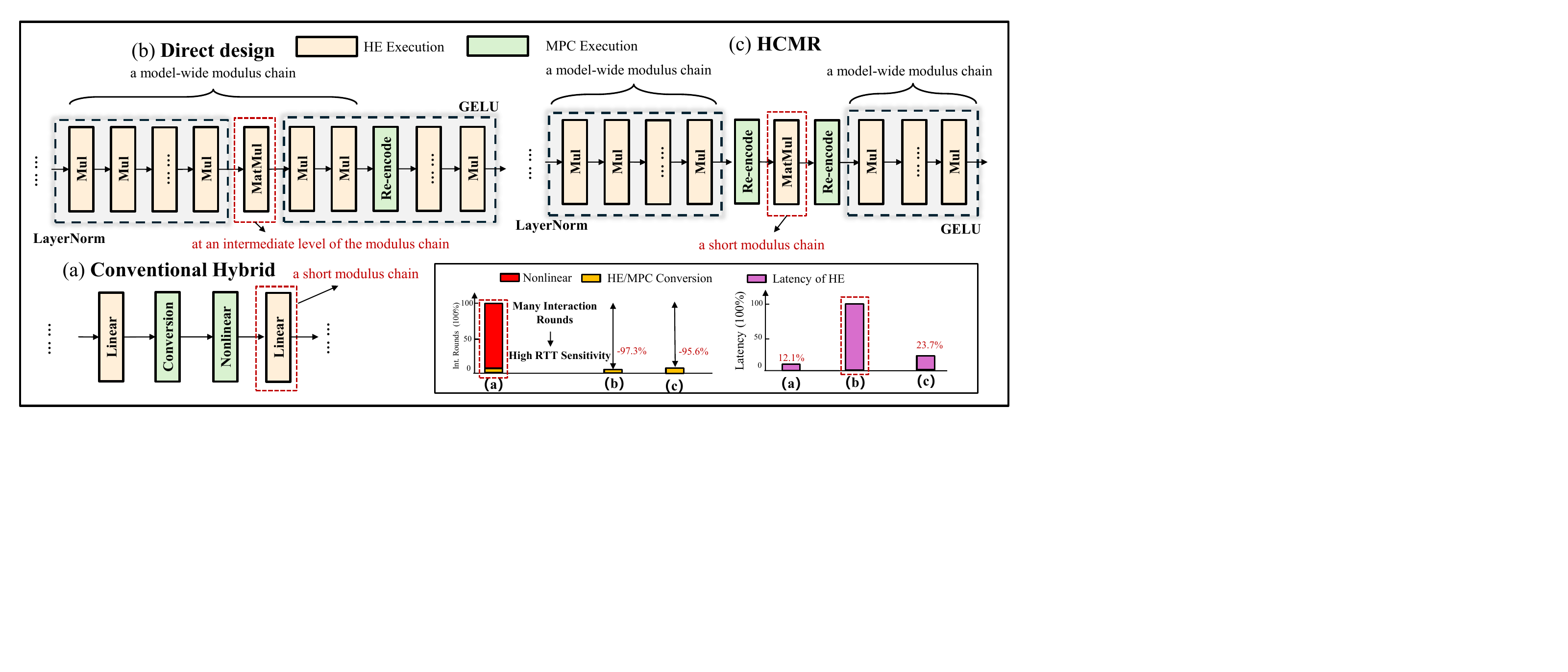}
    \caption{Comparison of conventional hybrid execution, a direct HE-centric design, and HCMR.
    (a) Conventional hybrid execution incurs frequent interaction from HE/MPC conversion and nonlinear MPC evaluation.
    (b) A direct HE-centric design reduces interaction but relies on model-wide modulus provisioning.
    (c) HCMR partitions inference into independently configured HE blocks connected by secure re-encoding.
    }
    \label{fig:hcmr-framework-variant}
\end{figure*}

\begin{figure}[t]
\centering
\includegraphics[width=\columnwidth]{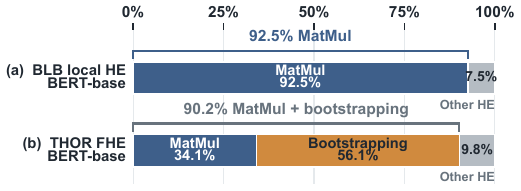}
\caption{Dominant HE costs on BERT-base: (a) BLB's~\cite{blb} local HE-time breakdown and (b) THOR's~\cite{thor} FHE runtime breakdown.}
\label{fig:intro-he-bottlenecks}
\end{figure}

Existing approaches make different tradeoffs between local computation and communication.
MPC-based systems evaluate models over secret shares but typically require substantial traffic and frequent interaction~\cite{secureml,abythree,cryptflow,cryptflowtwo,delphi,mpcformer,shaft}.
FHE-only systems avoid intermediate interaction during server-side evaluation, at the expense of costly homomorphic computation and depth management, including bootstrapping~\cite{polyformer,nexus,thor,powerformer,euston,moai}.
Hybrid HE/MPC systems combine these approaches, typically assigning linear computation to HE and nonlinear computation to MPC~\cite{gazelle,iron,bolt,bumblebee,blb}.
Recent systems, including BOLT~\cite{bolt}, BumbleBee~\cite{bumblebee}, and BLB~\cite{blb}, improve this balance through packing, nonlinear protocols, HE--MPC conversion, truncation, and operator fusion.

Nevertheless, reducing communication volume does not necessarily remove synchronization overhead or make local HE evaluation efficient.
Our analysis of BLB~\cite{blb} and BumbleBee~\cite{bumblebee} identifies two persistent bottlenecks:

\textit{\textbf{C1.} Sensitivity to network latency.} Current hybrid systems exhibit substantial sensitivity to increasing network RTT because nonlinear computation remains interactive.
At a fixed bandwidth of 400~Mbps, increasing RTT from 0.5 to 120~ms adds 4.9~minutes to BLB's BERT-base latency and 10.9~minutes to BumbleBee's (Figure~\ref{fig:intro-rtt-sensitivity}).
Although BLB's FineGrainFusion~\cite{blb} moves HE-friendly linear fragments within nonlinear layers into HE, its nonlinear core remains MPC-based.
Consequently, some boundaries are eliminated, but the remaining protocols still incur substantial synchronization overhead~\cite{blb,bumblebee}.

\textit{\textbf{C2.} Expensive HE matrix multiplication.} Local computation remains costly even when communication is reduced: matrix multiplication accounts for 92.5\% of BLB's local HE time on BERT-base (Figure~\ref{fig:intro-he-bottlenecks}(a)).
BLB uses slot-oriented packing to support both matrix and element-wise operations; its matrix kernels, however, require numerous rotations to align partial products.
The associated key switching makes these kernels expensive, despite the convenience of a common representation~\cite{blb}.
Efficient private inference must therefore address both synchronization and the local cost of encrypted matrix computation.

\subsection{Technical Overview}
\label{sec:intro-technical-details}

\begin{figure}[t]
\centering
\includegraphics[
  width=\columnwidth,
  trim=0pt 490pt 1180pt 6pt,
  clip
]{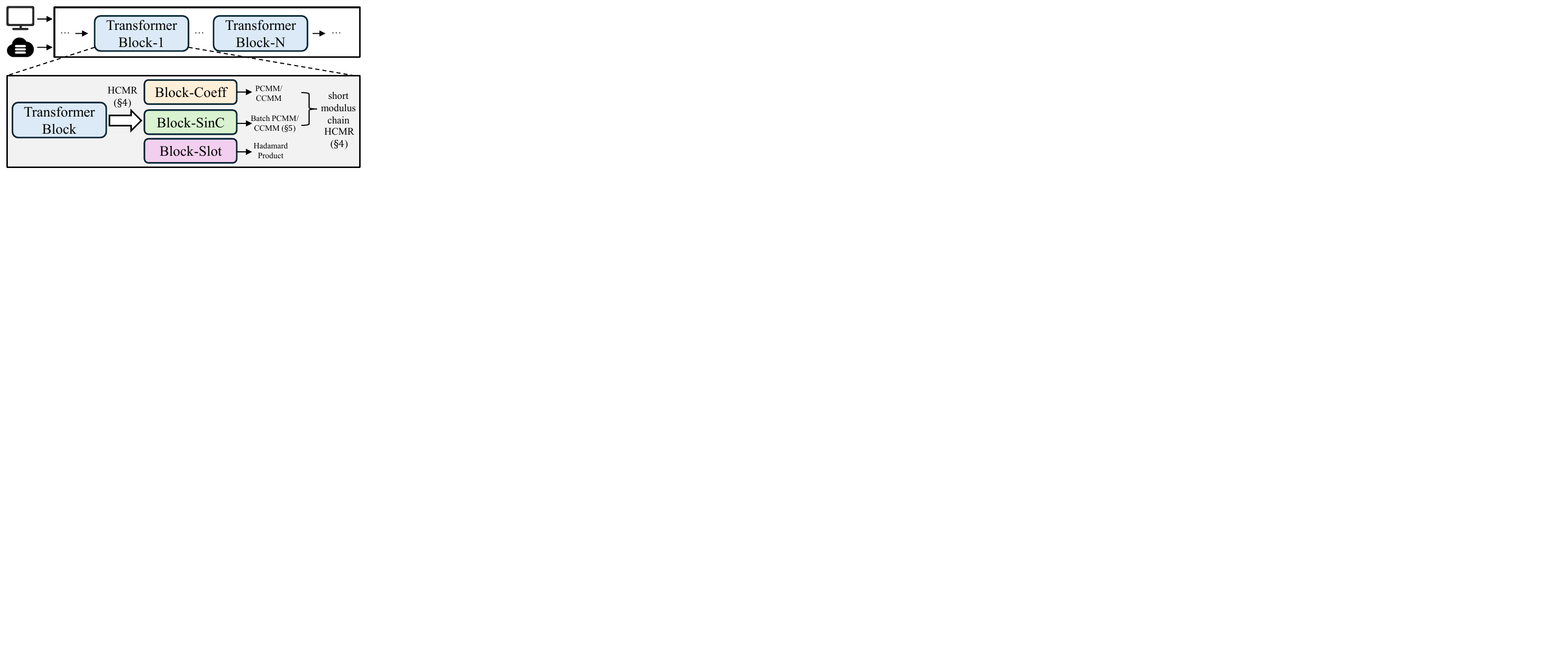}
\caption{Overview of Chameleon}
\label{fig:chameleon-schedule}
\end{figure}

Figure~\ref{fig:chameleon-schedule} illustrates the overall architecture of Chameleon. At the framework level, HE Computation with MPC Re-encoding (HCMR) organizes Transformer inference into independently configured HE blocks, each with an HE representation, packing layout, and local modulus budget tailored to its operators. All model arithmetic is evaluated in HE, while MPC is confined to secure re-encoding at selected block boundaries, producing fresh ciphertexts of intermediate values under the configuration required by the next block. At the kernel level, subring-adaptive SinC task packing further exploits workload-derived parallelism to improve packing utilization in existing BLAS-reduced matrix-multiplication kernels. Together, these two techniques address the interaction and matrix-computation bottlenecks identified above. Sections~\ref{sec:hcmr} and~\ref{sec:ring-adaptive-matmul}
present the two components in detail, respectively.

\indent\textcircled{\scriptsize 1}\ \textbf{HE Computation with MPC Re-encoding.}
As illustrated in Figure~\ref{fig:hcmr-framework-variant}(a), MPC-based nonlinear evaluation requires repeated synchronization, making conventional hybrid inference sensitive to network RTT.
Nonlinear arithmetic can instead be evaluated homomorphically through polynomial approximation: in THOR~\cite{thor}, matrix multiplication and bootstrapping account for 90.2\% of BERT-base runtime, while nonlinear polynomial evaluation occupies only a small fraction (Figure~\ref{fig:intro-he-bottlenecks}(b)).
This observation motivates keeping model arithmetic in HE and reserving MPC for state transitions at selected computation boundaries.

However, our measurements show that simply moving all arithmetic into HE incurs substantial homomorphic computation overhead (Figure~\ref{fig:hcmr-framework-variant}(b)).
The higher-degree polynomial approximations adopted to meet the target accuracy require substantial multiplicative depth and, consequently, a longer CKKS modulus chain.
When this budget is provisioned across the model, earlier matrix operations must retain levels reserved for downstream nonlinear evaluation, forcing them to execute under unnecessarily large active moduli.
Meanwhile, although a uniform representation can support the required arithmetic, different computation regions may benefit from different kernel encodings.
Efficient execution therefore requires both local modulus provisioning and careful organization of representation changes.

\emph{HE Computation with MPC Re-encoding (HCMR)} addresses these requirements through independently configured HE blocks (Figure~\ref{fig:hcmr-framework-variant}(c)).
Encoding-aware partitioning separates adjacent computations whose selected kernels use different representations, avoiding in-block homomorphic encoding conversion; MatMul-aware partitioning then places boundaries so that matrix kernels need not retain unnecessary downstream depth.
Compatible preceding operations may remain in the same block, with the original data dependencies preserved.
Each block receives a local modulus budget, while secure re-encoding establishes the representation and CKKS state required by subsequent computation.
This organization accommodates both uniform and heterogeneous encodings, replacing interactive nonlinear evaluation with sparse block-level transitions.

\indent\textcircled{\scriptsize 2}\ \textbf{Subring-Adaptive BLAS-Reduced Matrix Multiplication.}
HCMR controls where matrix kernels execute; their internal organization determines how efficiently they use the available HE capacity.
Prior BLAS-reduced constructions~\cite{ptct,ctct,fastblas} map plaintext--ciphertext matrix multiplication (PCMM) and ciphertext--ciphertext matrix multiplication (CCMM) to ordinary matrix products over ciphertext components, enabling optimized BLAS routines to perform the dominant computation.
FastBatch~\cite{fastbatchmm} extends this approach through SinC batching, which places independent matrix products in the local slots of a structured subring representation.

SinC's efficiency nevertheless depends on sufficient natural batching.
For a fixed physical CKKS ring, smaller matrix dimensions expose more local SinC positions, whereas the workload may provide too few independent products to occupy them.
This mismatch leaves capacity unused precisely when both matrices and natural batches are small.

Specifically, \emph{subring-adaptive SinC packing} reorganizes the conventional SinC layout so that a single ciphertext can encode entries from multiple rows or columns across a batch of matrices, rather than only the corresponding row or column of each matrix. Compatible submatrix products are packed into otherwise unused SinC slots, and their results are accumulated to recover the original matrix products.
The physical CKKS ring, cryptographic context, and inherited PCMM/CCMM reductions remain unchanged; the optimization instead adjusts the logical matrix granularity and task placement to better match the available parallelism.

\subsection{Contributions}
\label{sec:contributions}

Our contributions are summarized as follows.

\begin{itemize}
    \item[\textcircled{\scriptsize 1}]We present Chameleon, a low-interaction private Transformer inference system built on HCMR, a block-level execution framework. HCMR evaluates all model arithmetic in independently configurable HE blocks and reserves MPC for secure re-encoding at selected boundaries. Encoding-aware partitioning and MatMul-aware partitioning guide block construction, supporting both uniform and heterogeneous HE encodings with block-local modulus budgets.

    \item[\textcircled{\scriptsize 2}]We introduce subring-adaptive SinC task packing for BLAS-reduced homomorphic matrix multiplication, which exploits workload-derived block-product parallelism when natural batching is insufficient.
    For a batch of four \(128\times128\) matrices, Chameleon reduces the ciphertext count by \(4\times\) and accelerates PCMM and CCMM by \(5.4\times\) and \(5.8\times\), respectively.
    
    \item[\textcircled{\scriptsize 3}] We implement Chameleon on both CPUs and GPUs and evaluate it on GPT2-base, BERT-base, and BERT-large under diverse network conditions. Chameleon reduces interaction rounds by 22.8$\times$ and 32.6$\times$ relative to BLB and BOLT, respectively; and achieves end-to-end speedups of up to 4.0$\times$ and 3.5$\times$ over BLB and BumbleBee, respectively.
    
\end{itemize}

\section{Background and Threat Model}
\label{sec:background}

This section introduces the notation and cryptographic concepts required to describe Chameleon.
We first summarize CKKS and the HE representations used by different Transformer operators, followed by the additive-sharing primitives underlying secure re-encoding.
Detailed matrix-reduction identities, subring-adaptive correctness arguments, and the composed security proof are deferred to Appendices~\ref{app:matrix-reduction}--\ref{app:security}.

\subsection{Notation}

We write \(P_0\) for the client, \(P_1\) for the server,
\(W\) for the server's model parameters, and \(D\) for the
Transformer hidden dimension.
The symbol \(\approx\) denotes numerical approximation
in CKKS arithmetic or polynomial function evaluation.
In Appendix~\ref{app:security}, \(\approx_c\) denotes
computational indistinguishability.

For a power-of-two ring degree \(N\) and modulus \(q\),
let \(R_{q,N}=\mathbb{Z}_q[X]/(X^N+1)\).
A CKKS context specifies the ring degree, an RNS modulus
chain \((q_L,\ldots,q_0)\), a fresh encoding scale,
a public encryption key, and evaluation keys.
The client holds the corresponding secret key.
At level \(t\), the active modulus is
\(Q^{(t)}=\prod_{r=0}^{t}q_r\), abbreviated \(Q\)
when the level is clear.
At a re-encoding boundary from block \(i\) to block \(j\),
\(R_{Q_i,N_i}\) and \(R_{Q_j,N_j}\) denote the source
and target polynomial rings at their respective active moduli.

Let \(e\in\{\mathrm{slot},\mathrm{coeff},\mathrm{SinC}\}\)
denote the encoding.
We write \(\operatorname{Encode}_e(x;\Delta)\) and
\(\operatorname{Decode}_e(\cdot;\Delta)\) for encoding
and decoding at scale \(\Delta\).
In Algorithm~\ref{alg:secure-reencoding},
\(\operatorname{Encode}_i\) and \(\operatorname{Decode}_i\)
use the encoding and scale prescribed for the operand
in block \(i\), while \(\mathsf{Enc}_i\) and
\(\mathsf{Dec}_i\) denote CKKS encryption and decryption
under that block's keys.
When a tensor encodes to several plaintext polynomials,
\(\mathsf{Enc}_i(\operatorname{Encode}_i(x))\)
denotes the collection of their encryptions.

For a two-component ciphertext \(c\) and a plaintext
polynomial \(m\), \(c\boxplus m\) and \(c\boxminus m\)
add or subtract \(m\) in the first ciphertext component.
Addition of two ciphertexts is componentwise and is
written \(+\).
For additive sharing modulo \(M\),
\(\llbracket z\rrbracket_M^b\) denotes the share held
by \(P_b\), where \(b\in\{0,1\}\) and
\[
    \llbracket z\rrbracket_M^0
    +
    \llbracket z\rrbracket_M^1
    \equiv z\pmod{M}.
\]

Algorithm~\ref{alg:secure-reencoding} abbreviates these
shares as \(z_0,z_1\) when the modulus is clear.

\subsection{Cryptographic Primitives}
\label{sec:crypto-primitives}

\paragraph{CKKS encryption.}
CKKS supports approximate arithmetic on real or complex
values~\cite{ckks}.
Let \(m\in R_{Q,N}\) be a plaintext polynomial obtained
by encoding at scale \(\Delta\).
The secret key is a small polynomial \(s\), and the
public key is \(pk=(b,a)\), where \(a\) is uniform in
\(R_{Q,N}\) and \(b=-as+e_{\mathrm{pk}}\) for a small
error polynomial \(e_{\mathrm{pk}}\).
With fresh encryption randomness \(w,e_0,e_1\),
encryption and decryption satisfy
\[
\begin{aligned}
    c=(d_0,d_1)
    &=(m+bw+e_0,\;aw+e_1),\\
    \operatorname{Dec}(c)
    &=d_0+d_1s\\
    &=m+e_{\mathrm{pk}}w+e_0+e_1s\pmod{Q}.
\end{aligned}
\]

Decryption yields a noisy plaintext polynomial,
which is decoded at scale \(\Delta\) to recover the
approximate logical value.

Homomorphic addition acts componentwise on ciphertexts.
Multiplying two standard two-component ciphertexts
with scales \(\Delta_1\) and \(\Delta_2\) produces a
three-component ciphertext at scale \(\Delta_1\Delta_2\).
Relinearization restores the two-component form.
Rescaling at level \(t\) divides the scale by \(q_t\)
and removes that prime from the active modulus.

\paragraph{Slot encoding.}
The canonical CKKS embedding packs up to \(N/2\)
complex values into one plaintext polynomial.
Ring addition and multiplication act independently
in each slot, so ciphertext multiplication evaluates
a Hadamard product on the encoded vectors.
A cyclic slot rotation uses a Galois automorphism
followed by key switching.

\paragraph{Coefficient encoding.}
Coefficient encoding places scaled and rounded values
directly in the polynomial coefficients.
With this encoding, plaintext--ciphertext matrix
multiplication (PCMM) and ciphertext--ciphertext matrix
multiplication (CCMM) can be reduced to ordinary matrix
products over ciphertext components~\cite{ptct,ctct,fastblas}.

\paragraph{SinC encoding.}
SinC combines an outer coefficient encoding with
slot encoding in a subring~\cite{fastbatchmm}.
For a supported factorization \(N=dk\), let \(Y=X^d\)
and identify \(R_{q,k}=\mathbb{Z}_q[Y]/(Y^k+1)\)
with its image in \(R_{q,N}\).
The ambient ring is a free \(R_{q,k}\)-module with
basis \(1,X,\ldots,X^{d-1}\).
For \(z=(z_0,\ldots,z_{d-1})\), with
\(z_h\in\mathbb{C}^{k/2}\), SinC encodes
\[
\begin{aligned}
    \operatorname{Encode}_{\mathrm{SinC}}(z;\Delta)
    &=\sum_{h=0}^{d-1}X^h m_h(Y),\\
    m_h(Y)
    &=\operatorname{Encode}_{\mathrm{slot}}^{(k)}
    (z_h;\Delta).
\end{aligned}
\]

Each of the \(d\) module coordinates thus carries
\(k/2\) local complex slots.
FastBatch~\cite{fastbatchmm} applies the PCMM and CCMM
reductions over \(R_{q,k}\) to evaluate compatible
matrix products in distinct local slots.
Appendix~\ref{app:matrix-reduction} gives the
corresponding identities.

\paragraph{Additive sharing and modulus conversion.}
HCMR follows BLB~\cite{blb} in converting between CKKS
ciphertexts and additive shares, using modulus-conversion
protocols based on BOLT~\cite{bolt} and SiRNN~\cite{sirnn}.
At a boundary from block \(i\) to block \(j\),
\(\mathsf{FieldToRing}_{Q_i\rightarrow 2^\ell}\)
converts additive shares of the source polynomial
coefficients from \(\mathbb{Z}_{Q_i}\) to
\(\mathbb{Z}_{2^\ell}\), where \(\ell\) is the
fixed-point word width.
After re-encoding,
\(\mathsf{RingToField}_{2^\ell\rightarrow Q_j}\)
converts shares of the target coefficients to
\(\mathbb{Z}_{Q_j}\).
For inputs within the supported ranges, these conversions
preserve the values represented by the shares under
the prescribed fixed-point conventions.

\subsection{Threat Model}
\label{sec:threat-model}

We consider two-party private inference between a client \(P_0\), which holds the private input \(x\), and a server \(P_1\), which holds the proprietary model parameters \(W\).
As in prior private Transformer inference systems~\cite{iron,cheetah,blb,bumblebee,bolt,powerformer,thor,moai,euston,nexus}, we assume a static semi-honest adversary that corrupts at most one party.
Both parties follow the protocol but may attempt to infer additional information from their views.
Chameleon protects the client's input and intermediate activations from the server and protects the model parameters from the client.
The model architecture and public protocol configuration are known to both parties~\cite{iron,cheetah,blb,bumblebee,bolt,powerformer,thor,moai,euston,nexus}.
Further security discussion is provided in
Appendix~\ref{app:security}.

\section{Related Work}
\label{sec:related-work}

\noindent\textbf{FHE-only Transformer inference.}
NEXUS~\cite{nexus}, Powerformer~\cite{powerformer}, and THOR~\cite{thor} develop non-interactive Transformer inference through HE-friendly nonlinear approximations, specialized packing, and rotation-efficient matrix multiplication.
More recent MOAI~\cite{moai} and Euston~\cite{euston} further exploit batched execution and module-level optimizations to amortize FHE cost.
These systems eliminate online interaction but retain the computation and depth-management costs of model-wide HE execution.
Chameleon instead uses MPC-assisted re-encoding to partition inference into independently provisioned HE blocks.

\noindent\textbf{MPC-Based and Hybrid HE/MPC Inference.}
Early systems such as Iron~\cite{iron} established the common hybrid design of evaluating linear operators in HE and nonlinear operators in MPC.
BOLT~\cite{bolt}, BumbleBee~\cite{bumblebee}, and BLB~\cite{blb} subsequently improve this design through more efficient packing, HE/MPC conversion, nonlinear protocols, truncation, and operator fusion, with BLB further moving HE-friendly fragments across conventional layer boundaries~\cite{blb}.
Despite these optimizations, nonlinear computation remains MPC-backed and therefore interactive.
Chameleon changes this role assignment: all Transformer arithmetic is evaluated in HE, while MPC is restricted to secure re-encoding between HE computation blocks.

\noindent\textbf{BLAS-reduced homomorphic matrix multiplication.}
Bae et al.~\cite{ptct} reduce PCMM to ordinary matrix multiplications over ciphertext components, enabling the dominant computation to exploit optimized BLAS libraries; Park~\cite{ctct} extends this approach to CCMM, and subsequent work generalizes the BLAS-based linear-algebra framework~\cite{fastblas}.
FastBatch~\cite{fastbatchmm} further introduces SinC-based batching, which interprets the CKKS ring through a subring/module structure and evaluates multiple smaller PCMM/CCMM instances while preserving the same underlying reductions.
However, its efficiency depends on sufficient natural-batch parallelism, and recent FHE implementations continue to employ slot-encoded multiplication for shapes with insufficient natural batching~\cite{llama2ckks}.
Chameleon retains the existing PCMM and CCMM reductions and SinC kernels, but introduces subring-adaptive SinC packing to improve slot utilization under insufficient natural batching.



\section[HCMR: HE Computation with MPC Re-encoding]{HCMR: HE Computation with\\MPC Re-encoding}
\label{sec:hcmr}

Approximating Softmax, LayerNorm, and GELU by polynomial
circuits expresses Transformer inference as an arithmetic
circuit amenable to CKKS evaluation.
The choice of encoding and the choice of modulus chain
affect different aspects of this evaluation.
The encoding determines how operations on ciphertexts
act on the underlying tensor entries.
The modulus chain must accommodate the multiplicative
depth and precision required along each computation path.
Under a single chain, an early matrix multiplication
may therefore operate at a large modulus solely to
retain levels needed by later operators.

HCMR partitions the public circuit into blocks of
noninteractive homomorphic evaluation.
Each block uses one logical encoding and a CKKS context
chosen for its local depth and precision requirements.
A change in the encoding required by adjacent operators
induces a block boundary.
Even when the encoding is the same, a boundary after
a matrix multiplication can separate its modulus budget
from that of the subsequent computation.
At each scheduled boundary, the parties use MPC-assisted
re-encoding to obtain ciphertexts of the intermediate
tensor in the state required by the next block.
All model arithmetic takes place within the HE blocks.

\subsection{HE Computation Blocks}
\label{sec:hcmr-blocks}

An HE computation block \(B\) is a subgraph of the public
arithmetic circuit whose operators use a common encoding
and CKKS context.
Given the encrypted inputs and the corresponding evaluation
keys, the server evaluates \(B\) in dependency order without
interacting with the client.
The output ciphertexts encode the result of the subcircuit
up to CKKS approximation error.

Each block uses a modulus chain chosen for its
multiplicative depth and precision requirements.
Within this fixed context, each rescaling step removes
one RNS prime from the active modulus and updates the
ciphertext scale.
Section~\ref{sec:hcmr-matmul-partitioning} uses the number
of primes active at each operation to estimate its
homomorphic evaluation cost.

\subsection{Criteria for Circuit Partitioning}
\label{sec:hcmr-partitioning}

Given the public arithmetic circuit and the homomorphic
implementation selected for each operator, HCMR determines
block boundaries in two steps.
It first introduces a boundary wherever a data dependency
connects operators that use different encodings.
Within a region that uses a common encoding, it may
introduce a further boundary to control the active modulus
at a matrix multiplication.
Both steps preserve the data dependencies of the original
circuit.

\subsubsection{Encoding-aware partitioning}
\label{sec:hcmr-encoding-partitioning}

All three encodings in Section~\ref{sec:crypto-primitives}
support homomorphic addition, but their suitability for
multiplication depends on the operator.
Slot encoding natively supports Hadamard products because
ciphertext multiplication acts componentwise on aligned slots.
Slot-based matrix multiplication, however, uses rotations
to align the terms of each inner product, and repeated
rotations incur substantial key-switching cost.
Coefficient encoding is well suited to matrix multiplication
because it reduces PCMM and CCMM to matrix products over
ciphertext components~\cite{ptct,ctct,fastblas}.
SinC extends this approach to batched matrix multiplication
by combining coefficient encoding across matrix coordinates
with slot encoding within an embedded subring.
Corresponding entries from several compatible products occupy
distinct local slots, allowing all of the products to be
evaluated in a single invocation~\cite{fastbatchmm}.

These properties can favor different encodings on
consecutive operators.
For example, when a matrix multiplication evaluated in
coefficient or SinC encoding feeds a polynomial activation,
the activation's slotwise Hadamard products require the
intermediate tensor in slot encoding.
Performing this conversion homomorphically introduces
additional ciphertext operations and can consume modulus
levels before the activation is evaluated.
HCMR therefore places an MPC-assisted re-encoding boundary
at the encoding change.
This allows the matrix multiplication and the activation
to use their respective preferred encodings while avoiding
homomorphic conversion within either block.

\noindent\textit{\textbf{Rule 1 (Encoding homogeneity).}
For each data dependency \(u\rightarrow v\), let \(e_u\)
and \(e_v\) denote the encodings selected for the two operators.
If \(e_u\neq e_v\), HCMR places a block boundary on that
dependency and securely re-encodes the output of \(u\) in \(e_v\).}

\subsubsection{MatMul-aware partitioning}
\label{sec:hcmr-matmul-partitioning}

Advances in homomorphic matrix multiplication have made
slot encoding an efficient choice for workloads with
suitable packing and batching opportunities.
Batched Transformer inference provides two examples.
MOAI~\cite{moai} uses column packing to eliminate rotations
in its PCMM and interleaved batching to reduce rotations
in its CCMM.
Euston~\cite{euston} likewise reduces rotation counts
with matrix multiplication algorithms designed for
batched inference.
We therefore consider the case in which both a matrix
multiplication and the Hadamard products in a subsequent
polynomial activation use slot encoding.

Under this assignment, Rule~1 permits the matrix
multiplication and the activation to share an HE block.
If they do, the matrix multiplication must execute with
enough active RNS primes to sustain the rescalings required
by the activation.
Placing a boundary immediately after the matrix product
gives the activation its own modulus budget and allows
the matrix multiplication to execute at a lower modulus.

More generally, HCMR allows each operator to use any
encoding supported by its homomorphic implementation.
Whether the circuit uses one encoding throughout or
different encodings for different operators, HCMR applies
the same two partitioning rules.
Together, Rules~1 and~2 support efficient homomorphic
evaluation by confining encoding changes to block
boundaries and limiting the modulus levels that matrix
multiplications must retain for subsequent operations.

\noindent\textbf{Modulus-weighted cost.}
For a candidate block \(B\), let \(\mathcal{H}_B\)
and \(\mathcal{M}_B\) denote its Hadamard products and
matrix multiplications, respectively.
We estimate the HE arithmetic cost by
\[
    \widehat{C}_{\mathrm{HE}}(B)
    =
    \sum_{i\in\mathcal{H}_B\cup\mathcal{M}_B}
    w_i L_i,
\]
where \(L_i\) is the number of active RNS primes at
operation \(i\).
For a given ring degree, tensor geometry, packing layout,
and implementation, \(w_i\) represents the per-prime
cost of that operation.
Under this model, retaining one additional prime at
operation \(i\) increases its estimated cost by \(w_i\),
so boundary placement matters most at operations with
large per-prime costs.

\begin{figure}[t]
    \centering
    \includegraphics[width=0.98\columnwidth]
    {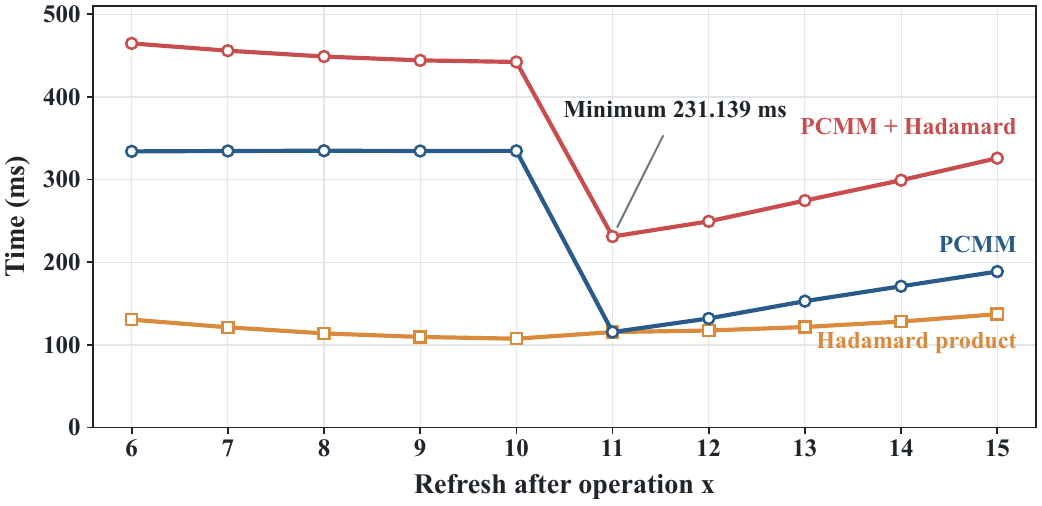}
    \caption{HE arithmetic time versus the re-encoding
    position in
    \(H^{10}\rightarrow\mathrm{PCMM}\rightarrow H^{10}\).
    PCMM is operation 11.}
    \label{fig:hcmr-refresh-position}
\end{figure}

Figure~\ref{fig:hcmr-refresh-position} compares boundary
placements for the slot-encoded sequence
\(H^{10}\rightarrow\mathrm{PCMM}\rightarrow H^{10}\),
where \(H^{10}\) denotes ten successive Hadamard products.
Among the placements tested, re-encoding immediately after
the PCMM (operation 11) yields the lowest combined HE
arithmetic time of 231.139~ms.
The reduction in PCMM time outweighs the slight increase
in cumulative Hadamard-product time.This comparison indicates that, in this setting, matrix multiplication is more sensitive than Hadamard products to the number of active RNS primes.

\noindent\textit{\textbf{Rule 2 (Matrix multiplication at low modulus).}
When a region uses the same encoding for Hadamard products
and matrix multiplication, HCMR favors placing a block
boundary immediately after the matrix multiplication so
that it can execute at a lower active modulus.}

\subsection{Execution across HE Blocks}
\label{sec:hcmr-execution}

Given the public partition from
Section~\ref{sec:hcmr-partitioning}, the server \(P_1\)
evaluates each block under its assigned CKKS context.
Interaction occurs at a scheduled boundary when the
encrypted output of one block must be placed in the
input state of the next.

\subsubsection{Secure Re-encoding}
\label{sec:hcmr-secure-reencoding}

Algorithm~\ref{alg:secure-reencoding} converts the source
ciphertexts to additive shares over \(\mathbb{Z}_{2^\ell}\),
where \(\ell\) is the fixed-point bit width.
The parties decode and re-encode the tensor on their
respective shares, then convert the resulting shares
to ciphertexts under the target CKKS context.
The conversions between ciphertexts and additive shares
follow BLB~\cite{blb} and use the modulus-conversion
protocols of Section~\ref{sec:crypto-primitives}.

\begingroup

\RestyleAlgo{ruled}
\SetAlgorithmName{Algorithm}{Algorithm}{List of Algorithms}
\SetAlgoCaptionSeparator{\enspace}

\SetAlFnt{\small}
\SetAlCapFnt{\small}
\SetAlCapNameFnt{\small}
\SetAlCapSty{textbf}
\SetAlCapNameSty{textnormal}
\SetAlgoSkip{smallskip}

\setlength{\algomargin}{0pt}
\SetAlCapHSkip{0pt}

\begin{algorithm}[!t]
\caption{Secure re-encoding across HE blocks}
\label{alg:secure-reencoding}

\DontPrintSemicolon
\LinesNotNumbered

\setlength{\parskip}{0pt}
\setlength{\parindent}{0pt}

\noindent\textbf{Input.}
\(P_1\) holds \(\mathsf{Enc}_i(\mathsf{Encode}_i(x))\).
\(P_0\) holds the source secret key.
\par

\noindent\textbf{Output.}
\(P_1\) obtains
\(\mathsf{Enc}_j(\mathsf{Encode}_j(\widetilde{x}))\),
where \(\widetilde{x}\approx x\).
\par

\smallskip

Here \(i,j\) denote the source and target blocks,
and \(z_b\) denotes \(P_b\)'s additive share of \(z\).
\par

\vspace{1pt}
\hrule
\vspace{1pt}

\begin{list}{\arabic{enumi}:}{
    \usecounter{enumi}
    \setlength{\leftmargin}{1.3em}
    \setlength{\labelwidth}{1.0em}
    \setlength{\labelsep}{0.3em}
    \setlength{\itemindent}{0pt}
    \setlength{\itemsep}{0pt}
    \setlength{\parsep}{0pt}
    \setlength{\topsep}{0pt}
    \setlength{\partopsep}{0pt}
}

    \item \textbf{Mask.}
    For each source ciphertext \(c\), \(P_1\) computes
    \(r\xleftarrow{\$}R_{Q_i,N_i}\),
    \(u_1\leftarrow-r\), and
    \(c_m\leftarrow(c\boxplus r)+\mathsf{Enc}_i(0)\),
    using a fresh, independent encryption of zero.
    \(P_1\) sends \(c_m\) to \(P_0\).

    \item \textbf{Decrypt and convert.}
    \(P_0\) sets \(u_0\leftarrow\mathsf{Dec}_i(c_m)\).
    The parties invoke
    \((u_0,u_1)\leftarrow
    \mathsf{FieldToRing}_{Q_i\rightarrow 2^\ell}(u_0,u_1)\).

    \item \textbf{Re-encode.}
    The parties locally decode and re-encode their shares
    to obtain \(v_0,v_1\).
    The shared values satisfy
    \(\widetilde{x}=\mathsf{Decode}_i(u)\) and
    \(v=\mathsf{Encode}_j(\widetilde{x})\).

    \item \textbf{Convert target shares.}
    The parties invoke
    \((v_0,v_1)\leftarrow
    \mathsf{RingToField}_{2^\ell\rightarrow Q_j}(v_0,v_1)\).

    \item \textbf{Encrypt.}
    For each target polynomial, \(P_0\) sends
    \({Enc}_j(v_0)\) to \(P_1\).
    \(P_1\) outputs \({Enc}_j(v_0)\boxplus v_1\).

\end{list}

\end{algorithm}

\endgroup

\paragraph{Security.}
Before the CKKS-to-MPC conversion, the server adds
a fresh, independent encryption of zero to each source
ciphertext.
The resulting encryption error is included in the
decoded source value.
Appendix~\ref{app:security} defines the re-encoding
boundary-state functionality, including the parties'
prescribed private auxiliary outputs, and proves that
the interactive conversion securely realizes it in the
static semi-honest model under the security assumptions
and numerical conditions of the adopted conversion
protocols.

\subsubsection{Communication and Interaction}
\label{sec:hcmr-cost-analysis}

Conventional hybrid inference frameworks evaluate linear operators under HE and nonlinear operators via MPC, incurring substantial communication overhead from repeated MPC interactions. HCMR evaluates all model arithmetic under HE, including polynomial approximations of nonlinear operators, and uses MPC only for re-encoding between blocks. Its communication overhead arises primarily from HE/MPC conversions, and the number of interactions depends only on the number of re-encodings.

\section{Subring-Adaptive SinC Packing}
\label{sec:ring-adaptive-matmul}

HCMR fixes a CKKS context for each HE computation block.
Within a block that uses SinC, the ring degree \(N\) still
leaves a choice of the subring over which to represent
the matrix operands.
FastBatch~\cite{fastbatchmm} extends the PCMM and CCMM
reductions of~\cite{ptct,ctct,fastblas} to matrices over
an embedded subring.
It also uses batched products of submatrices to evaluate
rectangular matrix multiplications.
Chameleon builds on this construction by selecting the
subring degree according to the matrix dimensions and
the products available for joint evaluation.

The choice of subring matters when the computation
supplies too few independent matrix products to fill
a conventional SinC batch.
In this regime, products of submatrices from the same
multiplication provide an additional source of
parallelism.
Chameleon selects the smallest module rank for which
these products can be computed within the evaluation
count of the conventional representation.
Section~\ref{sec:subring-selection} derives the selection
criterion, and Section~\ref{sec:subring-execution}
describes the corresponding operand encoding and
output reconstruction.

\subsection{Module Rank and Batch Capacity}
\label{sec:sinc-utilization-limit}

\begin{figure*}[t]
    \centering
    \includegraphics[
        width=0.98\textwidth,
        trim=0pt 140pt 483pt 5pt,
        clip
    ]{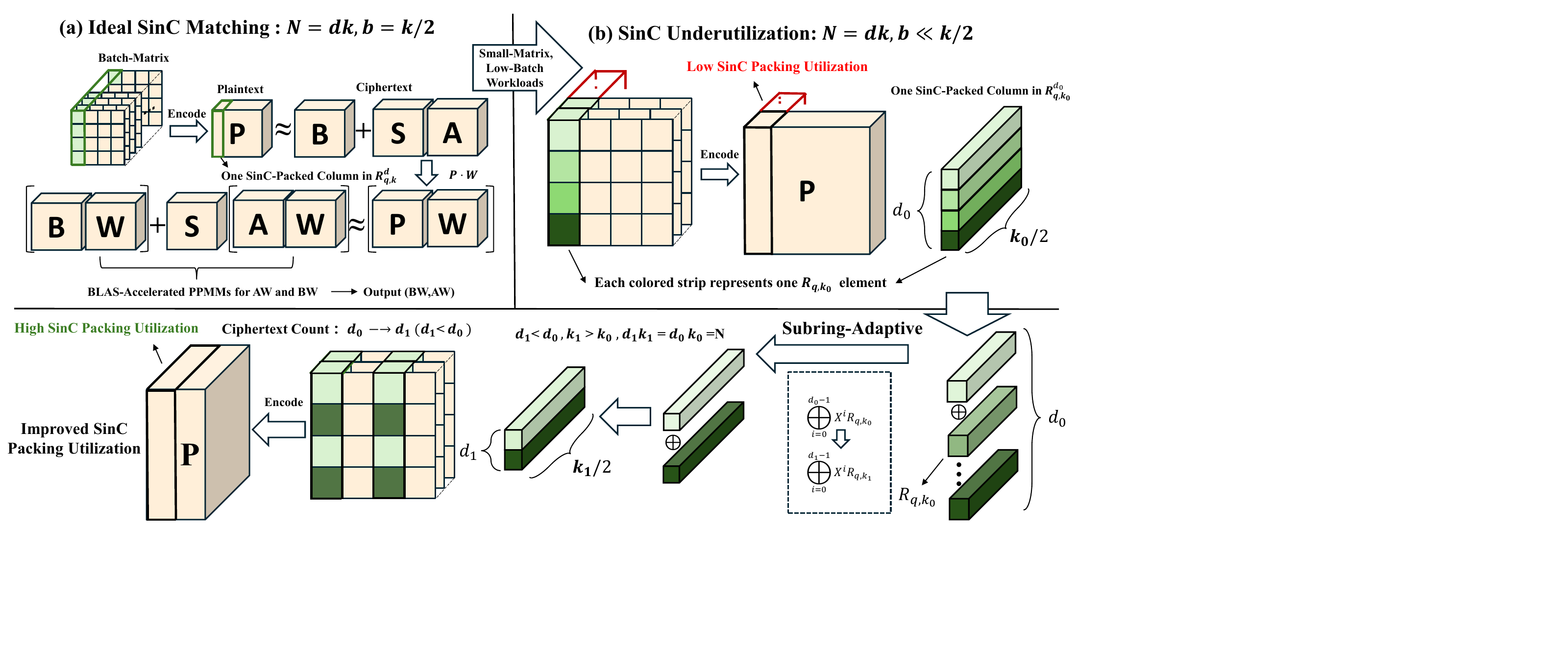}
    \caption{\textbf{Subring-adaptive SinC packing.}
    \textbf{(a)} A batch of \(b=k/2\) matrix products fills
    all local SinC slots.
    \textbf{(b)} When \(b\ll k_0/2\), conventional packing
    leaves most slots unused.
    Chameleon batches compatible submatrix products over
    a higher-degree subring of the same CKKS ring, reducing
    the number of ciphertexts per packed encrypted operand
    from \(d_0\) to \(d_1\).}
    \label{fig:ring-adaptive}
\end{figure*}

For a supported factorization \(N=dk\), let \(Y=X^d\)
and identify \(R_{q,k}=\mathbb{Z}_q[Y]/(Y^k+1)\)
with its image in \(R_{q,N}\).
The ambient ring is a free \(R_{q,k}\)-module of
rank \(d\), with decomposition
\[
    R_{q,N}
    =
    \bigoplus_{i=0}^{d-1} X^i R_{q,k}.
\]

In a SinC-encoded column, the \(i\)-th module coordinate
encodes the row-\(i\) entries of that column across
the batch, with one entry per local complex
slot~\cite{fastbatchmm}.
A row-oriented encoding exchanges the roles of
rows and columns.
Each module coordinate admits \(k/2\) complex slots.
Consequently, one packed evaluation can compute up to
\(k/2\) compatible products of \(d\times d\) matrices,
using \(d\) degree-\(N\) RLWE ciphertexts per encrypted
operand.
Since \(d(k/2)=N/2\), increasing the subring degree
gives each coordinate more slots while reducing the
number of coordinates per column.

Consider the conventional choice \(d=d_0\) for products
of \(d_0\times d_0\) matrices, and let \(k_0=N/d_0\).
Suppose \(b\leq k_0/2\) compatible products are
naturally available for batching.
Assigning one product to each occupied slot uses
a fraction
\[
    \frac{b}{k_0/2}
    =
    \frac{2b}{k_0}
\]
of the available slots.
Figure~\ref{fig:ring-adaptive}(a) illustrates the
full-batch case \(b=k_0/2\).
When \(b\ll k_0/2\), as in
Figure~\ref{fig:ring-adaptive}(b), most slots are unused.

Choosing a larger supported degree \(k>k_0\) reduces
the local matrix dimension to \(d=N/k\).
At this dimension, distinct slots can carry operands
for different submatrix products from the same original
multiplication.
A single ciphertext can therefore encode entries from
several columns, or several rows, of one original matrix.
The number of submatrix products, however, can grow
faster than the number of slots per evaluation.
Subring selection must therefore account for both the
available capacity and the number of compatible
products that must occupy it.

\subsection{A Criterion for Subring Selection}
\label{sec:matmul-subring}
\label{sec:subring-selection}

Fix a CKKS context with ring degree \(N\), and let \(k_0\)
denote the subring degree of the conventional SinC
representation.
For each supported degree \(k\geq k_0\), the ring \(R_{q,N}\)
has rank \(d_k=N/k\) over \(R_{q,k}\).
Increasing \(k\) reduces the number of ciphertexts needed
to represent a packed \(d_k\times d_k\) encrypted operand.
It can also increase the number of products needed to
express the original matrix multiplication at this smaller
dimension.
We therefore seek the smallest local dimension for which
the number of SinC evaluations is at most that of the
conventional representation.

\noindent\textbf{Products at a given rank.}
Consider \(C=AB\), where \(A\in\mathbb{R}^{m\times n}\)
and \(B\in\mathbb{R}^{n\times p}\).
After zero-padding each dimension to a multiple of \(d_k\),
write \(A=(A_{\alpha,\gamma})\) and
\(B=(B_{\gamma,\beta})\) as matrices of
\(d_k\times d_k\) submatrices.
Each output submatrix satisfies
\[
    C_{\alpha,\beta}
    =
    \sum_{\gamma=0}^{\lceil n/d_k\rceil-1}
    A_{\alpha,\gamma}B_{\gamma,\beta}.
\]

The summands can be evaluated independently.
A single multiplication therefore contributes
\[
    \left\lceil\frac{m}{d_k}\right\rceil
    \left\lceil\frac{n}{d_k}\right\rceil
    \left\lceil\frac{p}{d_k}\right\rceil
\]
submatrix products.
For example, choosing \(d_k=d_0/2\) for two
\(d_0\times d_0\) operands yields eight submatrix products,
while the number of complex slots per evaluation only doubles.
Whether the smaller rank is advantageous thus depends on
how many of these products can share an evaluation.

\noindent\textbf{Number of SinC evaluations.}
We group products that are available at the same evaluation
stage and have the same multiplication type, operand
orientation, and primitive configuration.
Within each group, a product ordinarily occupies one
complex slot.
When the primitive supports real--imaginary
pairing~\cite{fastbatchmm}, two real-valued products with
a common operand can share a slot.
For a common right operand \(V\), this follows from
\[
    (U_0+\mathrm{i}U_1)V
    =
    U_0V+\mathrm{i}U_1V.
\]

The analogous identity holds for a common left operand.
If group \(g\) contains \(t_g\) products and the packing
forms \(r_g\) disjoint pairs, the group requires
\(L_g(k)=t_g-r_g\) complex slots.
Since one SinC evaluation accommodates at most \(k/2\)
slots from a single group, the total evaluation count is
\[
    \Gamma(k)
    =
    \sum_g
    \left\lceil
        \frac{L_g(k)}{k/2}
    \right\rceil.
\]

We apply the same grouping and pairing rules to every
candidate, including \(k_0\).
Appendix~\ref{app:subring-selection} gives the
compatibility conditions.

\noindent\textbf{Selection rule.}
Let \(\mathcal{K}\) be the set of subring degrees
supported by the required primitives, with
\(k_0\in\mathcal{K}\).
Chameleon selects
\[
    k^\star
    =
    \max\left\{
        k\in\mathcal{K}
        \mid k\geq k_0,\;
        \Gamma(k)\leq\Gamma(k_0)
    \right\},
    \qquad
    d^\star=\frac{N}{k^\star}.
\]

The conventional degree \(k_0\) is always feasible.
Since \(d_k=N/k\), the largest feasible degree gives
the smallest number of degree-\(N\) RLWE ciphertexts
per packed encrypted square operand, namely \(d^\star\),
subject to the evaluation-count constraint.
At this degree, the component matrix products have
dimension \(d^\star\) and entries in \(R_{q,k^\star}\).
Their arithmetic cost, together with operand preparation
and output reconstruction, also contributes to
end-to-end latency.

\subsection{Slotwise Evaluation and Reconstruction}
\label{sec:subring-execution}
\label{sec:subring-reconstruction}

Fix the configuration \((d^\star,k^\star)\) selected
in Section~\ref{sec:subring-selection}.
Within each compatibility group, the individual products
and admissible pairs form evaluation batches of at most
\(k^\star/2\) occupied slots.
For each batch, the two operands use a common slot assignment.
This assignment determines both which matrices are multiplied
at each slot and where their product contributes to the
original output.

\noindent\textbf{Operand encoding.}
Let \(A_\ell,B_\ell\in\mathbb{C}^{d^\star\times d^\star}\)
denote the operands assigned to local slot \(\ell\),
with zero matrices at unused slots.
For a pair of real-valued products sharing an operand,
the shared operand remains real, while the other two
matrices form the real and imaginary parts of a single
complex operand.
A submatrix that occurs in several products is represented
at each slot where it is required.

Consider a column-oriented encoding of the left operand,
and let \(Y=X^{d^\star}\).
For each local matrix coordinate \((i,j)\), the entries
at that coordinate across the batch define a subring
polynomial \(a_{ij}(Y)\).
The \(j\)-th encoded column is then given by
\[
\begin{aligned}
    a_{ij}(Y)
    &=
    \operatorname{Encode}_{\mathrm{slot}}^{(k^\star)}
    \left(
        \bigl((A_\ell)_{ij}\bigr)_{\ell=0}^{k^\star/2-1};
        \Delta
    \right),\\
    \mu_j(X)
    &=
    \sum_{i=0}^{d^\star-1}
    X^i a_{ij}\left(X^{d^\star}\right).
\end{aligned}
\]

The right operand uses the same slot assignment in the
row or column orientation required by the primitive.
Since \(j\) indexes a column of each \emph{local} matrix,
\(\mu_j\) can represent entries from several columns of
one original matrix.
The analogous property holds for rows under a
row-oriented encoding.
In either orientation, one packed encrypted square
operand consists of \(d^\star\) degree-\(N\)
RLWE ciphertexts.

\noindent\textbf{Slotwise evaluation.}
To see why the products can share an evaluation,
consider the ideal packed matrices \(P_A\) and \(P_B\)
before CKKS scaling and rounding.
Their entries lie in
\(\mathbb{R}[Y]/(Y^{k^\star}+1)\).
Let \(\phi_\ell\) denote evaluation at the root
corresponding to slot \(\ell\), applied entrywise.
The common slot assignment gives
\(\phi_\ell(P_A)=A_\ell\) and
\(\phi_\ell(P_B)=B_\ell\).
Since \(\phi_\ell\) preserves addition and multiplication,
\[
    \phi_\ell(P_AP_B)
    =
    \phi_\ell(P_A)\phi_\ell(P_B)
    =
    A_\ell B_\ell.
\]

The SinC-based PCMM and CCMM primitives realize this
product on encrypted inputs~\cite{ptct,ctct,fastblas,fastbatchmm}.
PCMM uses two component matrix products over
\(R_{q,k^\star}\).
CCMM uses four such products together with
ciphertext-matrix transposition and relinearization.
Both primitives apply CKKS rescaling.
Accounting for CKKS approximation, the logical output
at each occupied slot satisfies
\(\widehat{V}_\ell\approx A_\ell B_\ell\).
Appendix~\ref{app:matrix-reduction} gives the underlying
reductions, and
Appendix~\ref{app:packed-evaluation-correctness}
establishes their slotwise correctness.

\noindent\textbf{Output reconstruction.}
For a fixed original multiplication \(C=AB\), let
\(\widehat{T}_{\alpha,\gamma,\beta}\) denote the evaluated
partial product corresponding to
\(A_{\alpha,\gamma}B_{\gamma,\beta}\).
An unpaired product occupies its assigned slot.
For paired products, the real and imaginary parts of
the slot give the two designated results.
Summing over the inner submatrix index \(\gamma\)
recovers each output submatrix:
\[
    \widehat{C}_{\alpha,\beta}
    =
    \sum_{\gamma}\widehat{T}_{\alpha,\gamma,\beta}
    \approx
    \sum_{\gamma}A_{\alpha,\gamma}B_{\gamma,\beta}
    =
    C_{\alpha,\beta}.
\]

The original multiplication, destination submatrix,
and channel associated with each result are determined
by the public computation structure and the selected
configuration.
Reassembling the output submatrices and removing the
public zero padding yields \(\widehat{C}\approx AB\)
in the original \(m\times p\) dimensions, as shown in
Appendix~\ref{app:subring-correctness}.

\section{Evaluation}
\label{sec:evaluation}

\subsection{Experimental Setup}
\label{sec:experimental-setup}

\noindent\textbf{Implementation.}
We implement Chameleon in C++.
The CPU implementation builds on EzPC~\cite{ezpc} and OpenBLAS~\cite{openblas}, while the GPU implementation uses PhantomFHE~\cite{phantomfhe} , cuBLAS~\cite{cublas} and cuBLASLt~\cite{cublaslt};MPC-assisted re-encoding is implemented with EzPC~\cite{ezpc}.
We set the security parameter to $\lambda = 128$.
For values represented in MPC, we use a ring bit-width of $\ell = 60$ and a fixed-point scale of $s = 40$.
For HE evaluation, Chameleon configures the CKKS context separately for each computation module according to its tensor geometry, numerical precision, and local multiplicative depth. Appendix~\ref{app:communication} reports the polynomial degree, modulus chain, and scale used by each module.
For nonlinear operators, Chameleon uses the Softmax and LayerNorm polynomial approximations from Euston~\cite{euston} and the GELU polynomial approximation from MOAI~\cite{moai}.
We reuse only these polynomial fits; Appendix~\ref{app:polynomials} gives their exact forms.

\noindent\textbf{Test Environment.}
All experiments are conducted on Alibaba Cloud.
Our local testbed is one \texttt{ecs.gn8ia.16xlarge} instance equipped with 64 vCPUs on AMD EPYC\textsuperscript{TM} Genoa 9T34 processors and one NVIDIA L20 GPU with 48~GB of memory.
All results reported in this paper are obtained on this platform.

We use Linux traffic control to emulate different network conditions.
For the Local Area Network (LAN) setting, we use 1~Gbps bandwidth and 0.5~ms round-trip time.
For the Wide Area Network (WAN) setting, we simulate four configurations: WAN1 (400~Mbps, 4~ms), WAN2 (400~Mbps, 80~ms), WAN3 (100~Mbps, 4~ms), and WAN4 (100~Mbps, 80~ms).

\nocite{glue,huggingface}
\noindent\textbf{Baselines.}
We compare Chameleon against representative private Transformer inference systems spanning three approaches: hybrid HE/MPC systems BOLT~\cite{bolt}, BumbleBee~\cite{bumblebee}, and BLB~\cite{blb}; MPC-based systems SHAFT~\cite{shaft} and SIGMA~\cite{sigma}; and the FHE-only system THOR~\cite{thor}.
We rerun the official implementations of all baselines on the same platform.

\noindent\textbf{Models and Datasets.}
Following BOLT~\cite{bolt}, BumbleBee~\cite{bumblebee}, and BLB~\cite{blb}, we evaluate Chameleon on GPT2-base, BERT-base, and BERT-large.
For accuracy evaluation, we use the RTE, SST-2, and QNLI datasets from GLUE~\cite{glue}.
We use pretrained models from Hugging Face~\cite{huggingface}.
\begin{table}[t]
\centering
\caption{Accuracy (\%) for plaintext inference (pt.) and Chameleon encrypted inference (ct.) across GPT2-base, BERT-base, and BERT-large.}
\label{tab:accuracy-comparison}
\tabledatastyle
\setlength{\tabcolsep}{1.2pt}
\renewcommand{\arraystretch}{1.04}
\begin{tabularx}{\columnwidth}{@{}HYYYYYY@{}}
\toprule
\rowcolor{TableHeaderBlue}
& \TblBandSpan{2}{GPT2-base}
& \TblBandSpan{2}{BERT-base}
& \TblBandSpan{2}{BERT-large} \\
\rowcolor{TableHeaderBlueLight}
\TblSubHead{Dataset}
& \TblSubHead{pt.} & \TblSubHead{ct.}
& \TblSubHead{pt.} & \TblSubHead{ct.}
& \TblSubHead{pt.} & \TblSubHead{ct.} \\
\midrule
RTE   & 66.065 & 65.722 & 67.509 & 67.690 & 74.007 & 73.827 \\
SST-2 & 91.170 & 91.170 & 92.546 & 92.546 & 93.463 & 93.515 \\
QNLI  & 87.132 & 87.136 & 91.580 & 91.562 & 92.239 & 92.232 \\
\bottomrule
\end{tabularx}
\end{table}

\begin{table}[t]
\centering
\caption{CPU latency (s) and ciphertext usage of batched $128\times128$ matrix multiplication.}
\label{tab:matmul-comparison}
\fontsize{7.2}{8.0}\selectfont
\setlength{\tabcolsep}{0.5pt}
\renewcommand{\arraystretch}{0.88}
\begin{tabularx}{\columnwidth}{@{}UVEZVEZ@{}}
\toprule
\rowcolor{TableHeaderBlue}
& \TblBandSpan{3}{CCMM}
& \TblBandSpan{3}{PCMM} \\
\midrule
\rowcolor{TableHeaderBlueLight}
\TblSubHead{Input $(b,n,m)$}
& \TblSubHead{Method} & \TblSubHead{Latency (s)}
& \TblSubHead{SinC No.}
& \TblSubHead{Method} & \TblSubHead{Latency (s)}
& \TblSubHead{SinC No.} \\
\midrule
\multirow{2}{*}{$(4,128,128)$}
& \cite{fastbatchmm} & 0.92 & 256 & \cite{fastbatchmm} & 0.43 & 128 \\
& Chameleon & \textbf{0.16} & 64 & Chameleon & \textbf{0.08} & 32 \\
\midrule
\multirow{2}{*}{$(8,128,128)$}
& \cite{fastbatchmm} & 0.92 & 256 & \cite{fastbatchmm} & 0.43 & 128 \\
& Chameleon & \textbf{0.37} & 128 & Chameleon & \textbf{0.17} & 64 \\
\midrule
\multirow{2}{*}{$(16,128,128)$}
& \cite{fastbatchmm} & 0.92 & 256 & \cite{fastbatchmm} & 0.43 & 128 \\
& Chameleon & \textbf{0.38} & 128 & Chameleon & \textbf{0.18} & 64 \\
\bottomrule
\end{tabularx}
\end{table}

\subsection{MatMul Protocol Comparison}
\label{sec:eval-matmul}

Table~\ref{tab:matmul-comparison} isolates Chameleon's subring-adaptive matrix multiplication.
We compare Chameleon with the reference SinC-based BLAS-reduced construction~\cite{fastbatchmm} on batched \(128\times128\) CCMM and PCMM while varying the natural batch size.
Both methods retain the inherited BLAS-reduced PCMM/CCMM kernels; Chameleon differs only in how the fixed CKKS ring is logically organized and how workload-internal tasks are packed into SinC.

For batch size \(B=4\), Chameleon reduces the input ciphertext count by \(4\times\) for both CCMM and PCMM and lowers latency from 0.92 to 0.16\,s and from 0.43 to 0.08\,s, respectively, corresponding to \(5.8\times\) and \(5.4\times\) speedups.
At \(B=8\) and \(16\), it retains a \(2\times\) ciphertext reduction and achieves \(2.4\)--\(2.5\times\) lower latency.
The decreasing advantage as the natural batch grows is consistent with Section~\ref{sec:subring-selection}: regular SinC already exposes more useful natural-batch parallelism, leaving less opportunity for Chameleon to reduce the module rank without increasing the BLAS-kernel invocation count.

\subsection[End-to-End Performance and Network Robustness]{End-to-End Performance and\\Network Robustness}
\label{sec:end-to-end-evaluation}

\noindent\textbf{Accuracy Comparison.}
We evaluate plaintext and Chameleon encrypted inference for GPT2-base, BERT-base, and BERT-large on three GLUE datasets using pretrained models from Hugging Face~\cite{huggingface}, without additional fine-tuning.
Since digit-panel GEMM is exact at the modular level~\cite{ptct}, the remaining differences arise from CKKS/fixed-point rounding and polynomial approximation.

\begin{table}[t]
\centering
\caption{End-to-end performance comparison with existing private Transformer inference frameworks.}
\label{tab:e2e-comparison}
\fontsize{6.7}{7.5}\selectfont
\setlength{\tabcolsep}{1.1pt}
\renewcommand{\arraystretch}{1.02}

\begin{tabularx}{\columnwidth}{
@{}
>{\hsize=1.15\hsize\linewidth=\hsize
  \centering\arraybackslash}X
>{\hsize=1.65\hsize\linewidth=\hsize
  \centering\arraybackslash}X|
*{4}{
  >{\hsize=.86\hsize\linewidth=\hsize
    \centering\arraybackslash}X
}|
>{\hsize=.76\hsize\linewidth=\hsize
  \centering\arraybackslash}X
@{}
}

\toprule
\rowcolor{TableHeaderBlue}
& &
\multicolumn{4}{c|}{
  \cellcolor{TableHeaderBlue}\TblHead{Latency (min)}
}
& \TblHead{Comm.}
\\

\midrule
\rowcolor{TableHeaderBlueLight}
\TblHead{Model}
& \TblHead{Framework}
& \TblHead{LAN}
& \TblHead{WAN2}
& \TblHead{WAN3}
& \TblHead{WAN4}
& \TblHead{(GB)}
\\

\midrule

\multirow{9}{*}{
  \begin{tabular}[c]{@{}c@{}}
  GPT2-base\\
  64 tok.
  \end{tabular}
}
& BOLT
& 8.0 & 32.4 & 32.2 & 51.8 & 34.8
\\
& BumbleBee
& \textbf{0.8} & 7.2 & 4.5 & 10.4 & 2.5
\\
& SHAFT
& 1.8 & 6.0 & 15.6 & 17.4 & 5.7
\\
& BLB
& 3.0 & 6.0 & 5.1 & 7.6 & \textbf{1.5}
\\
& SIGMA
& 6.3 & 23.1 & 23.7 & 37.1 & 28.7
\\
& \textbf{Chameleon}
& 1.6 & \textbf{2.2} & \textbf{3.7} & \textbf{3.8} & 1.8
\\

\cmidrule(l){2-7}

& SHAFT-GPU
& 1.6 & 5.8 & 15.4 & 17.2 & 5.7
\\
& BLB-GPU
& 2.3 & 5.4 & 4.2 & 4.8 & \textbf{1.5}
\\
& \textbf{Chameleon-GPU}
& \textbf{0.5} & \textbf{1.0} & \textbf{2.5} & \textbf{2.7} & 1.8
\\

\midrule

\multirow{10}{*}{
  \begin{tabular}[c]{@{}c@{}}
  BERT-base\\
  128 tok.
  \end{tabular}
}
& BOLT
& 25.8 & 83.0 & 88.6 & 133.6 & 63.6
\\
& BumbleBee
& \textbf{1.4} & 9.8 & 9.4 & 16.6 & 5.8
\\
& SHAFT
& 3.1 & 9.3 & 28.2 & 30.1 & 10.4
\\
& BLB
& 7.4 & 11.3 & 11.4 & 14.8 & \textbf{3.0}
\\
& SIGMA
& 9.1 & 31.8 & 31.7 & 49.9 & 34.4
\\
& \textbf{Chameleon}
& 1.9 & \textbf{2.8} & \textbf{5.9} & \textbf{6.2} & 3.3
\\

\cmidrule(l){2-7}

& THOR-GPU
& \multicolumn{4}{c|}{13.7}
& --
\\
& SHAFT-GPU
& 2.9 & 9.0 & 27.9 & 29.8 & 10.4
\\
& BLB-GPU
& 2.8 & 6.7 & 7.2 & 10.1 & \textbf{3.0}
\\
& \textbf{Chameleon-GPU}
& \textbf{0.8} & \textbf{1.7} & \textbf{4.8} & \textbf{5.0} & 3.3
\\

\midrule

\multirow{9}{*}{
  \begin{tabular}[c]{@{}c@{}}
  BERT-large\\
  128 tok.
  \end{tabular}
}
& BOLT
& 61.0 & 142.8 & 225.2 & 277.6 & 158.9
\\
& BumbleBee
& \textbf{4.1} & 18.7 & 24.7 & 37.0 & 15.2
\\
& SHAFT
& 8.7 & 24.0 & 77.1 & 80.8 & 28.4
\\
& BLB
& 16.0 & 23.6 & 27.8 & 33.7 & \textbf{7.8}
\\
& SIGMA
& 21.6 & 90.3 & 103.5 & 156.5 & 92.8
\\
& \textbf{Chameleon}
& 5.1 & \textbf{7.2} & \textbf{15.4} & \textbf{15.7} & 8.4
\\

\cmidrule(l){2-7}

& SHAFT-GPU
& 7.8 & 23.1 & 76.1 & 79.9 & 28.4
\\
& BLB-GPU
& 6.9 & 14.4 & 19.1 & 24.9 & \textbf{7.8}
\\
& \textbf{Chameleon-GPU}
& \textbf{2.2} & \textbf{4.3} & \textbf{12.4} & \textbf{12.8} & 8.4
\\

\bottomrule
\end{tabularx}

\end{table}

\begin{figure*}[!t]
\centering
\includegraphics[width=0.98\textwidth]{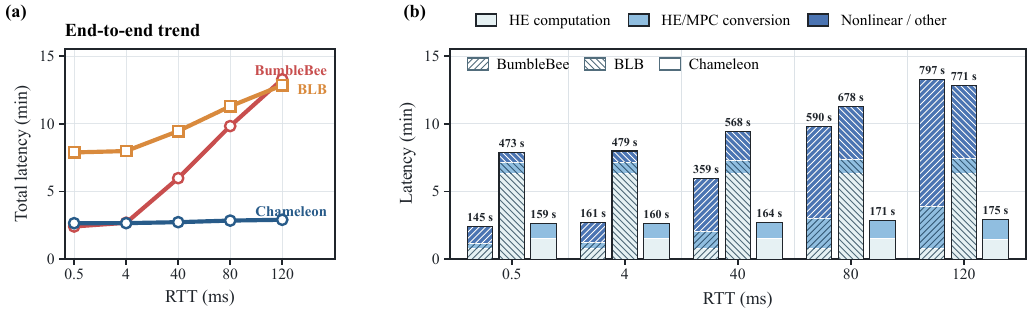}
\caption{Measured CPU RTT sensitivity and latency composition on BERT-base with sequence length 128 at 400~Mbps.
Panel (a) shows the corresponding end-to-end totals.
Panel (b) decomposes latency into local HE computation, HE/MPC conversion, and nonlinear/other stages; values above the bars report end-to-end latency to the nearest second.}
\label{fig:latency-analysis}
\end{figure*}

\noindent\textbf{End-to-End Comparison.}
Table~\ref{tab:e2e-comparison} reports the end-to-end latency and communication of Chameleon and the evaluated private Transformer inference baselines on CPU and GPU.
On the matched CPU testbed, Chameleon achieves the lowest latency among the evaluated CPU implementations under every reported WAN configuration.
Under LAN, BumbleBee achieves lower latency because its lower local computation cost outweighs the additional synchronization overhead.
As network delay and communication cost increase, however, Chameleon achieves lower end-to-end latency.
The largest measured improvements over BLB and BumbleBee occur on BERT-base under WAN2, where Chameleon is 4.0$\times$ faster than BLB (11.3 versus 2.8 minutes) and 3.5$\times$ faster than BumbleBee (9.8 versus 2.8 minutes).
Across the three models and reported WAN configurations, Chameleon is also 2.7--5.1$\times$ faster than SHAFT and 5.4--12.5$\times$ faster than SIGMA.
Across the three models, Chameleon communicates 1.8--8.4~GB, remaining close to BLB while substantially reducing WAN latency.

The GPU measurements show similar benefits over interactive baselines under WAN conditions.
By removing interactive nonlinear evaluation from the online execution, Chameleon reduces synchronization overhead under high network latency.
Across all three models, Chameleon-GPU achieves lower latency than BLB-GPU and SHAFT-GPU under every evaluated network configuration.
These results further demonstrate that reducing synchronization is particularly beneficial for private inference over wide-area networks.
On BERT-base, THOR-GPU takes 13.7~minutes on our testbed, whereas Chameleon-GPU takes 0.8--5.0~minutes across the evaluated network configurations.
Overall, the matched CPU and GPU results consistently demonstrate Chameleon's performance advantages in wide-area networks.

\begin{figure*}[t]
\centering
\includegraphics[width=\textwidth]{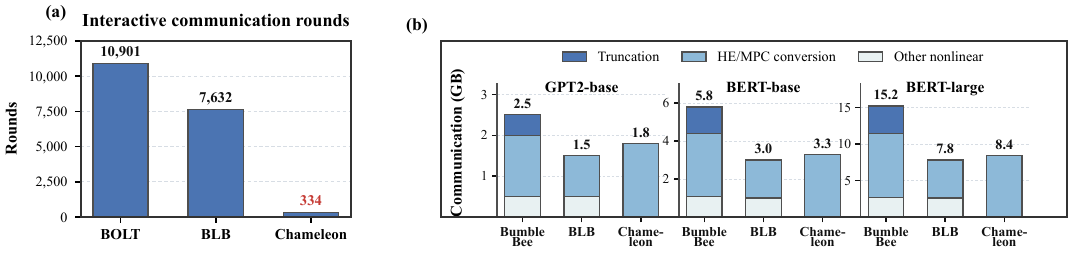}
\caption{Interactive rounds and measured online communication on Bert-base with 128 tokens.
(a) Interactive communication rounds for BOLT, BLB, and Chameleon.
(b) Measured online communication totals for BumbleBee, BLB, and Chameleon; GPT2-base uses 64 tokens, whereas BERT-base and BERT-large use 128 tokens.}
\label{fig:communication-comparison}
\end{figure*}

\noindent\textbf{Latency Analysis.}
Figure~\ref{fig:latency-analysis} isolates RTT sensitivity at a fixed bandwidth of 400~Mbps.
As RTT increases from 0.5 to 120~ms, BumbleBee's end-to-end latency rises from 145 to 797~s because its HE/MPC conversions and nonlinear MPC protocols repeatedly synchronize the two parties.
BLB reduces such interaction through FineGrainFusion~\cite{blb}; however, its nonlinear core remains in MPC, and its latency still increases from 473 to 771~s.

Meanwhile, FineGrainFusion enlarges continuous HE regions and therefore increases the multiplicative depth and modulus levels carried through them, making HE computation a substantial fixed cost.
Chameleon avoids both effects through HCMR: nonlinear operators are evaluated locally in HE, while selected re-encoding boundaries reconstruct fresh ciphertexts so that multiplicative depth does not propagate across blocks.
Consequently, each block uses only the modulus budget required by its local circuit, and interaction is confined to a small number of re-encoding boundaries.
Together with representation-specialized matrix multiplication, this limits local HE overhead while substantially reducing synchronization rounds.
As a result, Chameleon's latency increases only from 159 to 175~s over the same RTT range.

\noindent\textbf{Communication Analysis.}
Figure~\ref{fig:communication-comparison} jointly compares interactive communication rounds and total online traffic.
By restricting interaction to selected re-encoding boundaries, Chameleon requires only 334 rounds, compared with 10,901 for BOLT and 7,632 for BLB.
We do not report a corresponding round count for BumbleBee because its original work does not provide end-to-end communication rounds, while its SPU-based implementation does not expose native round counting due to its asynchronous and batched communication model.
Chameleon reduces the interaction count to 334 rounds while communicating 1.8, 3.3, and 8.4~GB for GPT2-base, BERT-base, and BERT-large, respectively.
This difference reflects HCMR's communication pattern: nonlinear operators no longer require interactive MPC, so the remaining online traffic is dominated by secure re-encoding boundaries rather than truncation and nonlinear protocols.
Appendix~\ref{app:communication} provides the corresponding per-stage breakdown.

\begin{table}[t]
\centering
\caption{Controlled end-to-end ablation measured on CPU. Latency is in minutes and communication is in GB. BLB+HCMR retains BLB’s matrix-multiplication methods while adopting HCMR’s block-wise HE execution and secure re-encoding schedule.}
\label{tab:hcmr-ablation}

\tabledatastyle
\setlength{\tabcolsep}{1.5pt}
\renewcommand{\arraystretch}{0.98}

\begin{tabularx}{\columnwidth}{@{}JQRRRRS@{}}
\toprule
\rowcolor{TableHeaderBlue}
\TblHead{Model}
& \TblHead{Variant}
& \TblHead{LAN}
& \TblHead{WAN2}
& \TblHead{WAN3}
& \TblHead{WAN4}
& \TblHead{Comm.} \\
\midrule
\multirow{3}{*}{
  \begin{tabular}[c]{@{}c@{}}
  GPT2-base\\
  64 tok.
  \end{tabular}
}
& BLB& 3.0 & 6.0 & 5.1 & 7.6 & 1.5 \\
& BLB+HCMR& 3.0 & 3.4 & 5.1 & 5.3 & 1.6 \\
& \textbf{Chameleon}& \textbf{1.6}& \textbf{2.2}& \textbf{3.7}& \textbf{3.8}& 1.8 \\
\midrule
\multirow{3}{*}{
  \begin{tabular}[c]{@{}c@{}}
  BERT-base\\
  128 tok.
  \end{tabular}
}
& BLB& 7.4 & 11.3 & 11.4 & 14.8 & 3.0 \\
& BLB+HCMR& 3.4 & 4.1 & 7.3 & 7.5 & 3.0 \\
& \textbf{Chameleon}& \textbf{1.9}& \textbf{2.8}& \textbf{5.9}& \textbf{6.2}& 3.3 \\
\midrule
\multirow{3}{*}{
  \begin{tabular}[c]{@{}c@{}}
  BERT-large\\
  128 tok.
  \end{tabular}
}
& BLB& 16.0 & 23.6 & 27.8 & 33.7 & 7.8 \\
& BLB+HCMR& 9.5 & 10.9 & 18.5 & 18.7 & 7.8 \\
& \textbf{Chameleon}& \textbf{5.1}& \textbf{7.2}& \textbf{15.4}& \textbf{15.7}& 8.4 \\
\bottomrule
\end{tabularx}
\end{table}

\subsection{Ablation Study}
\label{sec:hcmr-ablation}

Table~\ref{tab:hcmr-ablation} isolates the contributions of HCMR execution and Chameleon’s representation-specialized matrix multiplication.
\emph{BLB} denotes the original hybrid framework. 
\emph{BLB+HCMR} retains BLB’s slot-oriented matrix-multiplication methods while adopting HCMR’s block-wise HE execution and secure re-encoding schedule.
\emph{Chameleon} further replaces BLB's slot-oriented matrix multiplication with the representation-specialized matrix-multiplication design described in Section~\ref{sec:ring-adaptive-matmul}.
Consequently, comparing BLB with BLB+HCMR isolates the effect of HCMR execution, whereas comparing BLB+HCMR with Chameleon isolates the contribution of Chameleon’s matrix-multiplication design.

\noindent\textbf{Effect of HCMR execution.}
Compared with BLB, BLB+HCMR substantially reduces latency under wide-area network conditions while preserving nearly the same communication volume. Under WAN2, BLB+HCMR achieves 1.8--2.8$\times$ lower latency across the three models; under WAN4, the reduction is 1.4--2.0$\times$. Communication remains essentially unchanged: 1.5 versus 1.6~GB for GPT2-base, 3.0~GB for both variants on BERT-base, and 7.8~GB for both variants on BERT-large. Since the two variants retain the same matrix-multiplication methods, these results isolate the benefit of HCMR’s execution model: nonlinear computation is removed from interactive MPC, while online interaction is restricted to selected re-encoding boundaries.

\noindent\textbf{Effect of representation-specialized matrix multiplication.}
BLB+HCMR and Chameleon employ the same HCMR execution model but differ in their matrix-multiplication methods. Relative to BLB+HCMR, Chameleon reduces latency by 1.8--1.9$\times$ under LAN and by 1.2--1.5$\times$ across the evaluated WAN settings. This reduction results from replacing BLB’s rotation-intensive slot-oriented matrix multiplication with SinC-based attention PCMM/CCMM and coefficient-oriented feed-forward PCMM, together with the subring-adaptive optimization of Section~\ref{sec:ring-adaptive-matmul}. The associated communication increase is modest, from 1.6 to 1.8~GB on GPT2-base, 3.0 to 3.3~GB on BERT-base, and 7.8 to~8.4 GB on BERT-large.

\section{Discussion}
\label{sec:discussion}

\noindent\textbf{Role reassignment.}
Conventional hybrid HE/MPC systems use MPC as the computation domain for nonlinear operators, whereas HCMR uses MPC only as a representation-neutral transition interface between HE blocks.
Consequently, nonlinear arithmetic remains local in HE and interaction is confined to selected re-encoding boundaries.
The RTT sweep and the BLB-versus-BLB+HCMR ablation demonstrate that this role reassignment substantially reduces sensitivity to network synchronization. By construction, block-local re-encoding additionally prevents multiplicative depth from propagating across the full model.

\noindent\textbf{Reducing HCMR overhead.}
The remaining online cost of HCMR is dominated by re-encoding communication. More compact ciphertext/share representations and communication-efficient serialization could therefore reduce the payload associated with each boundary. In parallel, lower-depth polynomial approximations would reduce the modulus requirements of nonlinear HE blocks and could permit the coalescing of adjacent blocks when their HE states remain compatible.

\section{Conclusion}
\label{sec:conclusion}

We present Chameleon and its block-level HCMR framework for accelerating private Transformer inference.
HCMR evaluates all model arithmetic in independently configurable HE blocks, reserving MPC for secure re-encoding at selected boundaries.
Encoding-aware partitioning and MatMul-aware refinement tailor representations and modulus budgets to each block, reducing local HE overhead.
Subring-adaptive SinC task packing further exploits workload-derived block-product parallelism while retaining existing BLAS-reduced kernels.
On BERT-base, Chameleon requires only 334 interaction rounds, compared with 7,632 for BLB and 10,901 for BOLT.
Matched CPU experiments demonstrate end-to-end speedups of up to 4.0$\times$ over BLB and 3.5$\times$ over BumbleBee under WAN conditions.


\bibliographystyle{plainurl}
\bibliography{refs}

\section{Matrix-Encryption Identities for PCMM and CCMM}
\label{app:matrix-reduction}

Under SinC encoding, the PCMM and CCMM primitives in
Section~\ref{sec:subring-execution} reduce encrypted
matrix multiplication to matrix products over ciphertext
components in \(R_{q,k}\)~\cite{ptct,ctct,fastblas,fastbatchmm}.

\subsection{Matrix Encryption and the PCMM Reduction}
\label{app:pcmm-identity}

Fix a SinC factorization \(N=dk\), and let \(P\) be
the packed plaintext matrix over \(R_{q,k}\).
In a column-oriented encryption, let \(B\) and \(A\)
collect the first and second RLWE ciphertext components,
respectively, in the module basis
\(1,X,\ldots,X^{d-1}\).
The decryption relation is
\[
    P\approx B+SA,
    \qquad
    S=\operatorname{Toep}_{k}^{N}(\mathsf{sk}),
\]
where \(S\) represents multiplication by the secret key
in this basis.
The evaluator computes with the ciphertext components.
The matrix \(S\) serves only to express their
decryption relation.

For a plaintext right operand \(W\) of compatible
dimensions, associativity gives
\[
    PW\approx (B+SA)W=BW+S(AW).
\]

Thus, \((BW,AW)\) is a column-oriented encryption of
\(PW\) at the product scale.
The evaluator computes the two component matrix products
and applies CKKS rescaling to the resulting ciphertexts.

The corresponding identity for a plaintext left operand
follows from a row-oriented encryption
\(P\approx B+AS^\top\).
For a compatible plaintext matrix \(U\),
\[
    UP\approx U(B+AS^\top)=UB+(UA)S^\top.
\]

In this case, \((UB,UA)\) gives a row-oriented encryption
of \(UP\) before rescaling.
Both orientations therefore reduce PCMM to two matrix
products over \(R_{q,k}\)~\cite{ptct,fastblas,fastbatchmm}.
The same identities hold under coefficient encoding over
\(\mathbb{Z}_q\), with the corresponding matrix representation
of secret-key multiplication.

\subsection{The CCMM Reduction}
\label{app:ccmm-identity}

Let \(P\) and \(P'\) be packed matrices encrypted
under the same secret key and module basis.
Using ciphertext-matrix transposition (CMT) to obtain
the required orientation, write the left operand in
column form and the right operand in row form:
\[
    P\approx B+SA,
    \qquad
    P'\approx B'+A'S^\top.
\]

Expanding the product and grouping terms according
to the left action of \(S\) gives
\[
\begin{aligned}
    PP'
    &\approx (B+SA)(B'+A'S^\top)\\
    &=\bigl[BB'+(BA')S^\top\bigr]
      +S\bigl[AB'+(AA')S^\top\bigr].
\end{aligned}
\]

The four component matrix products are therefore
\(BB'\), \(BA'\), \(AB'\), and \(AA'\), all over
\(R_{q,k}\).

Each bracket has the form of a row-oriented
decryption relation.
Applying CMT to the corresponding component pairs
gives column-oriented representations satisfying
\[
\begin{aligned}
    BB'+(BA')S^\top
    &\approx D_0+SD_1,\\
    AB'+(AA')S^\top
    &\approx D_2+SD_3.
\end{aligned}
\]

Substitution yields
\[
    PP'\approx D_0+S(D_1+D_2)+S^2D_3.
\]

Since \(S^2\) represents multiplication by
\(\mathsf{sk}^2\), relinearization converts the last
term to the standard two-component representation
under \(\mathsf{sk}\).
Combining the components and rescaling gives a
column-oriented encryption of
\(PP'\)~\cite{ctct,fastblas,fastbatchmm}.

FastBatch~\cite{fastbatchmm} uses these reductions to
evaluate matrix products in distinct local SinC slots.
Chameleon selects the subring degree \(k^\star\) in
Section~\ref{sec:subring-selection} and assigns operands
to the resulting slots in
Section~\ref{sec:subring-execution}.

\section{Subring Selection and Correctness of SinC Packing}
\label{app:ring-adaptive-mm}

The argument has two parts.
First, the public assignment of submatrix products to
slots must realize the evaluation count used to select
the subring.
Second, each assigned product must contribute exactly
once to the prescribed output.
We establish these properties for the construction in
Sections~\ref{sec:subring-selection}
and~\ref{sec:subring-execution}.

\subsection{Compatibility and Evaluation Count}
\label{app:subring-refinement}
\label{app:subring-task-grouping}
\label{app:subring-selection}

For a candidate degree \(k\), identify each partial product
by its original multiplication and indices
\((\alpha,\gamma,\beta)\).
Products are grouped by evaluation stage, multiplication
type, operand orientation, and primitive configuration.
Within a group, two real-valued products may share a slot
if the public computation identifies a common left or
right operand and the primitive supports the corresponding
pairing.

If \(r_g\) disjoint pairs are formed among the \(t_g\)
products in group \(g\), the group occupies
\(L_g(k)=(t_g-2r_g)+r_g=t_g-r_g\) slots.
Filling batches of \(k/2\) slots within each group gives
the evaluation count
\[
    \Gamma(k)
    =
    \sum_g
    \left\lceil
        \frac{L_g(k)}{k/2}
    \right\rceil.
\]

This assignment specifies the batch, slot, and, for
paired products, real or imaginary component of each
partial product.
The same counting rule applies to the baseline \(k_0\).
Since \(k_0\) is feasible and \(N/k\) decreases with \(k\),
the largest feasible degree \(k^\star\) minimizes the
number of ciphertexts per packed encrypted square
operand, \(d^\star=N/k^\star\), subject to
\(\Gamma(k)\leq\Gamma(k_0)\).

\subsection{Correctness of Slotwise Evaluation}
\label{app:packed-evaluation-correctness}

In the ideal encoding ring
\(\mathbb{R}[Y]/(Y^{k^\star}+1)\), evaluation at the root
corresponding to slot \(\ell\) defines a ring
homomorphism \(\phi_\ell\).
For the packed matrices \(P_A,P_B\) of
Section~\ref{sec:subring-execution}, the common slot
assignment gives \(\phi_\ell(P_A)=A_\ell\) and
\(\phi_\ell(P_B)=B_\ell\).
Applying \(\phi_\ell\) entrywise yields
\[
\begin{aligned}
    \phi_\ell\bigl((P_AP_B)_{ij}\bigr)
    &=
    \sum_{h=0}^{d^\star-1}
    \phi_\ell\bigl((P_A)_{ih}\bigr)
    \phi_\ell\bigl((P_B)_{hj}\bigr)\\
    &=(A_\ell B_\ell)_{ij}.
\end{aligned}
\]

For paired real-valued products, the two admissible
orientations satisfy
\[
\begin{aligned}
    (U_0+\mathrm{i}U_1)V
    &=U_0V+\mathrm{i}U_1V,\\
    U(V_0+\mathrm{i}V_1)
    &=UV_0+\mathrm{i}UV_1.
\end{aligned}
\]

Thus the real and imaginary parts recover the two
designated products.
With the encrypted reductions of
Appendix~\ref{app:matrix-reduction}, the logical slot
output satisfies \(\widehat{V}_\ell\approx A_\ell B_\ell\),
up to CKKS encoding and evaluation error.

\subsection{Correctness of Logical Output Reconstruction}
\label{app:subring-correctness}

Fix a multiplication \(C=AB\), where
\(A\in\mathbb{R}^{m\times n}\) and
\(B\in\mathbb{R}^{n\times p}\).
After zero-padding each dimension to a multiple of
\(d^\star\), each output submatrix \(C_{\alpha,\beta}\)
is a sum of \(s=\lceil n/d^\star\rceil\) partial products
\(A_{\alpha,\gamma}B_{\gamma,\beta}\).
The public assignment in Appendix~\ref{app:subring-selection}
identifies each partial product by its batch and slot
and, for a paired slot, by its designated real or
imaginary component.
Since the pairs are disjoint and each unpaired product
occupies its own slot, every summand contributes exactly
once to its prescribed output submatrix.

Let \(\widehat{T}_{\alpha,\gamma,\beta}\) denote the
logical result assigned to \(A_{\alpha,\gamma}B_{\gamma,\beta}\).
By Appendix~\ref{app:packed-evaluation-correctness},
it equals
\(A_{\alpha,\gamma}B_{\gamma,\beta}+E_{\alpha,\gamma,\beta}\),
where \(E_{\alpha,\gamma,\beta}\) is the CKKS approximation
error for that partial product.
Summing over the inner index gives
\[
    \widehat{C}_{\alpha,\beta}
    =
    \sum_{\gamma=0}^{s-1}\widehat{T}_{\alpha,\gamma,\beta}
    =
    C_{\alpha,\beta}
    +
    \sum_{\gamma=0}^{s-1}E_{\alpha,\gamma,\beta}.
\]

Reassembling the submatrices and cropping to the original
\(m\times p\) dimensions therefore recovers \(AB\) exactly
for ideal slot evaluations.
Under CKKS, if each contributing partial product has
entrywise absolute error at most \(\varepsilon\),
each retained output entry has absolute error at most
\(s\varepsilon\).

\section{Security Analysis}
\label{app:security}

\paragraph{Security model and building blocks.}
We consider the static semi-honest model of
Section~\ref{sec:threat-model}.
Chameleon uses BLB's CKKS-to-MPC conversion
and MPC-to-CKKS construction, including their
fixed-point extension, rounding, and truncation
procedures~\cite{blb}.
The source and target contexts, packing layouts,
and conversion parameters are public.
We use the simulation-based definition of
Goldreich~\cite
{goldreich2004foundations} and the security
guarantees of the instantiated conversion
functionalities.

\paragraph{Boundary-state functionality.}
Consider a scheduled re-encoding boundary from HE block
\(i\) to block \(j\).
For every valid pair of application inputs, we consider
the boundary states generated by honest key generation
and the prescribed preceding execution of Chameleon.
For each resulting source ciphertext \(c\), the server
locally computes \(c'=c+\mathsf{Enc}_i(0)\), using fresh
zero-encryption randomness independent of the prior
execution.
The subsequent conversion uses fresh independent masks
as specified in Algorithm~\ref{alg:secure-reencoding}.

We analyze the interactive conversion starting from
this interface.
Let \(I_b\) denote the complete local state retained by
\(P_b\) at this point.
In particular, \(I_0\) includes the source decryption key,
while \(I_1\) includes the source ciphertexts, the
preprocessed ciphertexts, and the preprocessing randomness.
The public configuration is denoted by \(\mu\).

Define \(\mathcal{F}_{\mathrm{ReEnc}}^{\mathrm{st}}\)
as follows.
It first invokes BLB's
\(\mathcal{F}_{\mathrm{C2M}}\) under the source
context to obtain logical-value shares
\(\mathbf{t}_0,\mathbf{t}_1\).
It then applies the prescribed public packing
and target-encoding operations, using the adopted
numerical functionalities and
\textsf{RingToField}, to obtain target coefficient
shares \(\mathbf{v}_0,\mathbf{v}_1\).

Let \(\sigma_b\) be the ordered record of all interface
outputs delivered to \(P_b\) by these ideal calls,
including \(\mathbf{t}_b,\mathbf{v}_b\) and any prescribed
numerical auxiliary outputs.
These records contain interface outputs, not
the internal random tapes or communication
transcripts of their implementations.
The functionality independently samples target
encryption coins \(\boldsymbol{\rho}\) and computes
\[
    C_h
    =
    \mathsf{Enc}_j
    \bigl(v_{0,h}+v_{1,h};\rho_h\bigr)
\]
for every target polynomial \(h\).
Its private outputs are
\(
    O_0=(\sigma_0,\boldsymbol{\rho}),
    O_1=(\sigma_1,\mathbf{C}).
\)
The shares and encryption coins are private
auxiliary state already retained in the real
execution.
Only \(P_1\) obtains the target ciphertexts as
the application output of the boundary.

\begin{theorem}[Security of boundary-state conversion]
\label{thm:reenc-security}
Consider the jointly generated boundary states described
above.
Assume that the adopted conversion protocols securely
realize their specified functionalities for these inputs
and associated local states, and that the public parameters
satisfy their supported numerical conditions.
Then the interactive re-encoding conversion securely
realizes \(\mathcal{F}_{\mathrm{ReEnc}}^{\mathrm{st}}\)
against a static semi-honest adversary corrupting at most
one party, with the private auxiliary outputs specified
above.
\end{theorem}

\begin{proof}
Let \(\Pi\) denote the conversion protocol with
its private auxiliary outputs recorded.
Write \(\mathsf{View}_b^\Pi\) for the view of
\(P_b\), including its input state, local random
tape, and received messages.
Let \(\mathsf{Out}_b^\Pi\) be its output.
For
\[
    (O_0,O_1)
    \leftarrow
    \mathcal{F}_{\mathrm{ReEnc}}^{\mathrm{st}}
        (\mu;I_0,I_1),
\]
we construct polynomial-time simulators satisfying,
for \(b\in\{0,1\}\),
\[
\begin{aligned}
    &\bigl(
        \mathcal{S}_b(1^\lambda,\mu,I_b,O_b),
        O_0,O_1
    \bigr)\\
    &\qquad\approx_c
    \bigl(
        \mathsf{View}_b^\Pi,
        \mathsf{Out}_0^\Pi,
        \mathsf{Out}_1^\Pi
    \bigr).
\end{aligned}
\]
Each pair of outputs is generated by a single
execution of the corresponding functionality
or protocol.
We first consider the hybrid execution in which
the adopted conversion and numerical subprotocols
are replaced by their ideal functionalities.

\noindent\textbf{Corrupted client \(P_0\).}
Given \(I_0\) and
\(O_0=(\sigma_0,\boldsymbol{\rho})\), the simulator
reconstructs the client's ideal-call inputs and
outputs from its input state and the records in
\(\sigma_0\).
It performs the prescribed local packing and
encoding operations and reconstructs each
outgoing target ciphertext as
\(
    c_{0,h}
    =
    \mathsf{Enc}_j(v_{0,h};\rho_h).
\)
The randomness in the simulated client view is
the same randomness used by the functionality
to generate \(\mathbf{C}\).
Thus the simulated view preserves its joint
distribution with both private outputs.

\noindent\textbf{Corrupted server \(P_1\).}
Given \(I_1\) and
\(O_1=(\sigma_1,\mathbf{C})\), the simulator
reconstructs the server's ideal-call inputs,
outputs, and local computations.
For each target polynomial, it generates the
received ciphertext as
\(
    c_{0,h}=C_h\boxminus v_{1,h}.
\)
This is exactly the client's message because
\[
\begin{aligned}
    C_h\boxminus v_{1,h}
    &=
    \mathsf{Enc}_j
       (v_{0,h}+v_{1,h};\rho_h)
       \boxminus v_{1,h}\\
    &=
    \mathsf{Enc}_j(v_{0,h};\rho_h).
\end{aligned}
\]
The hybrid views and outputs therefore have
the required joint distribution.

Finally, replace each ideal call, in execution order,
with its real implementation.
By the assumed component security, the corresponding
simulator generates the corrupted party's internal
random tape and received messages from its local input
and prescribed output, as determined by \(I_b\), \(\mu\),
and the ordered records in \(\sigma_b\).

In particular, the CKKS-to-MPC simulator covers the
masked source ciphertext received by \(P_0\) and the
masking randomness held by \(P_1\).
The zero-encryption randomness is already retained
in \(I_1\).
The surrounding protocol accesses each subprotocol
through its prescribed input-output interface.
The assumed security of these calls and sequential
composition~\cite{goldreich2004foundations}
therefore establish the required joint computational
indistinguishability of the complete views and outputs.
\end{proof}
\paragraph{Correctness.}
The source conversion operates on \(c'\), so its
decoded value includes the error introduced by
the fresh zero encryption.
The subsequent encoding and modulus conversion
follow BLB's numerical conventions under the
public source and target configurations.
Within their supported ranges, the target shares
reconstruct the prescribed target representation,
including the specified rounding and truncation
effects.
The final ciphertext encrypts their sum and
additionally incurs the target encryption error.

\section{Polynomial Nonlinearities}
\label{app:polynomials}

Chameleon evaluates the polynomial approximations of
Softmax, LayerNorm, and GELU homomorphically using
CKKS slot encoding.
The Softmax and LayerNorm circuits follow Euston~\cite{euston},
and the GELU approximation follows MOAI~\cite{moai}.

\subsection{Softmax and LayerNorm}
\label{app:softmax}

\paragraph{Softmax.}
For exact Softmax, subtracting a common offset \(c\)
introduces a factor \(e^{-c}\) that cancels in the
normalization.
In the polynomial circuit above, the choice of \(c\)
can affect the approximation error through both
\(E_\tau\) and \(I_{\theta,\rho}\).
Using a public offset avoids computing the row maximum
homomorphically.
Each Softmax block fixes \(c,\tau,\theta,\rho\) for its
declared input range.

The reciprocal required by Softmax is evaluated with the fixed-iteration Goldschmidt construction.
For a positive input \(t\), a public scaling factor \(\rho\), and \(\theta\) iterations, we denote the resulting polynomial by
\[
I_{\theta,\rho}(t)
=
\rho(2-\rho t)
\prod_{j=1}^{\theta}
\left[1+(1-\rho t)^{2^j}\right],
\]
which approximates \(1/t\) when the scaled input lies in its valid range.
This is the closed form of the repeated squaring and multiplication procedure used by Euston~\cite{euston}.

Given a public offset \(c\) chosen such that \(z_i-c\leq0\) over the declared Softmax input range, Chameleon evaluates
\[
\widehat{\operatorname{Softmax}}(\mathbf{z})_i
=
E_\tau(z_i-c)I_{\theta,\rho}
\left(\sum_{j=1}^{m}E_\tau(z_j-c)\right).
\]
The offset cancels through normalization and avoids an encrypted maximum computation.
Euston uses the same constant-offset formulation for Softmax~\cite{euston}.
In Chameleon, \(\tau\), \(\theta\), and \(\rho\) are public parameters fixed by the corresponding HE block; we reuse the approximation circuit rather than Euston's adaptive parameter-selection policy.

\paragraph{LayerNorm.}
\label{app:layernorm}
For one token activation \(\mathbf{x}=(x_1,\ldots,x_D)\), where \(D\) is the hidden width defined in Section~\ref{sec:background}, let \(\bar{x}=D^{-1}\sum_{j=1}^{D}x_j\) and \(a_i=x_i-\bar{x}\).
Euston approximates the square root after scaling its input around one.
To avoid overloading the security parameter \(\lambda\), we denote this public LayerNorm scaling constant by \(\alpha_{\mathrm{LN}}\) and set \(v=\alpha_{\mathrm{LN}}\sum_{j=1}^{D}a_j^2\).
The scaling is selected so that \(v\) lies in the square-root approximation range.

The square root is approximated by the third-order expansion \(S_3(v)=1+\frac{1}{2}(v-1)-\frac{1}{8}(v-1)^2+ \frac{1}{16}(v-1)^3\), which Euston applies around \(v=1\) and for a scaled input in \((0,2)\)~\cite{euston}.
Reusing the reciprocal polynomial \(I_{\theta,\rho}\) above, Chameleon evaluates the \(i\)-th normalized component as
\[
\widehat{\operatorname{LayerNorm}}(\mathbf{x})_i
=
\gamma_{\mathrm{LN},i}a_i\sqrt{D\alpha_{\mathrm{LN}}}\,
I_{\theta,\rho}\left(S_3(v)\right)+\beta_{\mathrm{LN},i},
\]
where \(\gamma_{\mathrm{LN},i}\) and \(\beta_{\mathrm{LN},i}\) are the corresponding learned affine model parameters.
Thus, both the square-root and reciprocal operations in LayerNorm are replaced by fixed polynomial circuits and remain entirely inside the HE block.

\subsection{GELU}
\label{app:gelu}
Let \(g(x)=\sqrt{2/\pi}\,(x+0.044715x^3)\), and let
\(P_{23}(z)=\sum_{j=0}^{23}c_jz^j\) be the degree-23
approximation to \(\tanh(z)\) on \([-20,10]\) used by
MOAI~\cite{moai}.
Substituting \(P_{23}\) into the tanh approximation of
GELU gives
\[
    \widehat{\mathrm{GELU}}(x)
    =
    \frac{x}{2}\left(1+P_{23}(g(x))\right).
\]

\section{Per-Stage Communication Breakdown}
\label{app:communication}

At each scheduled boundary, HCMR re-encodes the intermediate
tensor for the receiving HE block.
Table~\ref{tab:modulus-chain} lists the CKKS parameters used at each computation
stage.
Table~\ref{tab:stage-communication} reports the corresponding ciphertext payload, which
depends on the number of ciphertexts used to encode the
tensor and on their ring degrees and active moduli.

\begin{table}[!htbp]
\centering
\caption{CKKS parameters by computation stage.}
\label{tab:modulus-chain}
\setlength{\tabcolsep}{3pt}
\renewcommand{\arraystretch}{1.16}
\small

\begin{tabularx}{\linewidth}{Xccc}
\toprule
\rowcolor{TableHeaderBlue}
\textbf{Module}
& \textbf{Degree \(N\)}
& \textbf{Modulus chain}
& \textbf{Scale} \\
\midrule

QKV
& \(8192\)
& \(\{60,40,60\}\)
& \(2^{40}\) \\

Attention score
& \(4096\)
& \(\{38,32,38\}\)
& \(2^{32}\) \\

Softmax
& \(32768\)
& \(\{58,38\times15,42,58\}\)
& \(2^{38}\) \\

Attention head
& \(4096\)
& \(\{38,32,38\}\)
& \(2^{32}\) \\

MHA
& \(8192\)
& \(\{60,40,60\}\)
& \(2^{40}\) \\

LayerNorm
& \(32768\)
& \(\{58,42\times6,53,53,40,58\}\)
& \(2^{40}\) \\

FC1
& \(8192\)
& \(\{60,40,60\}\)
& \(2^{40}\) \\

GELU
& \(32768\)
& \(\{60,45\times7,60\}\)
& \(2^{45}\) \\

FC2
& \(8192\)
& \(\{60,40,60\}\)
& \(2^{40}\) \\
\bottomrule
\end{tabularx}\par
\vspace{2pt}
\parbox{\linewidth}{\footnotesize
In the modulus chain, \(b\times t\) denotes \(t\) primes
of \(b\) bits each.}
\end{table}

\makeatletter
\if@firstcolumn\newpage\fi
\makeatother
\begin{table}[!htbp]
\centering
\caption{Main online communication incurred by Chameleon per Transformer encoder layer, in MB. Each row combines the A2H payload for entering one HE stage and the H2A payload for exporting its output. Setup, initialization, and auxiliary traffic are excluded.}
\label{tab:stage-communication}
\centering
\setlength{\tabcolsep}{2.5pt}
\small\renewcommand{\arraystretch}{1.16}
\begin{tabularx}{\linewidth}{Xrrr}
\toprule
\rowcolor{TableHeaderBlue}\textbf{Stage} & \textbf{GPT2-base} & \textbf{BERT-base} & \textbf{BERT-large} \\
\midrule
Attention layer       &  8.726 & 17.452 & 23.270 \\
Attention score       & 20.971 & 20.971 & 20.971 \\
Softmax               & 24.118 & 72.351 & 96.469 \\
Attention head        & 20.971 & 20.971 & 20.971 \\
Multi-head attention  &  3.958 &  7.915 & 10.554 \\
LayerNorm1            & 11.535 & 17.302 & 23.069 \\
FC1                   & 11.110 & 22.222 & 29.627 \\
GELU                  & 28.312 & 56.624 & 75.498 \\
FC2                   &  8.678 & 17.354 & 23.141 \\
LayerNorm2            & 11.535 & 17.302 & 23.069 \\
\midrule
\shortstack[l]{Total ciphertext\\payload per layer}
                      &149.914 &270.464 &346.639 \\
\bottomrule
\end{tabularx}
\end{table}

\end{document}